\documentclass[aps,prd,reprint,superscriptaddress,nofootinbib,floatfix]{revtex4-2}

\usepackage{amsmath,amssymb}
\usepackage{graphicx}
\usepackage[hidelinks]{hyperref}

\newcommand{\dd}{\mathrm{d}}
\newcommand{\Br}{\operatorname{Br}}
\newcommand{\GeV}{\mathrm{GeV}}
\newcommand{\mub}{\mu\mathrm{b}}
\newcommand{\sigmaVis}{\sigma_{\mathrm{vis}}}

\begin{document}
	
	\title{Low-mass dark showers in the ATLAS instanton search}
	
	\author{A. Capolupo}
	\email{capolupo@sa.infn.it}
	\affiliation{Dipartimento di Fisica ``E.R. Caianiello'', Università di Salerno,
		and INFN -- Gruppo Collegato di Salerno, Via Giovanni Paolo II, 132,
		84084 Fisciano (SA), Italy}
	
	\author{G. Pisacane}
	\email{gpisacane@unisa.it}
	\affiliation{Dipartimento di Fisica ``E.R. Caianiello'', Università di Salerno,
		and INFN -- Gruppo Collegato di Salerno, Via Giovanni Paolo II, 132,
		84084 Fisciano (SA), Italy}
	
	\begin{abstract}
		The excess reported by ATLAS in its search for low-mass instantons in quantum chromodynamics (QCD) motivates
		alternative interpretations of soft, nearly isotropic hadronic events. We
		investigate the production rates required for a confining dark sector to
		contribute to the excess. Next-to-leading-order QCD calculations show that narrow
		scalar and pseudoscalar portals generated by heavy vectorlike color triplets fall
		well below the required rate under the specified mass, Yukawa, and
		asymptotic-freedom conditions. Direct quark production gives larger rates, but
		remains insufficient for the narrow vectors considered here.
		A broad scalar can raise the inclusive rate at a large effective
		gluon coupling. In the simulated scenario, same-collision
		hadronic activity pushes many events above the charged-track
		window, and matching the vertex to fermion loops further reduces
		the rate. We compare the resulting particle-level track
		distributions with the public ATLAS shapes.
	\end{abstract}
	
	\maketitle
	
	\section{Introduction}
	\label{sec:intro}
	
	The distribution of particles produced in hadronic collisions reflects both the
	underlying partonic interaction and the subsequent nonperturbative dynamics. At
	low invariant masses, multiplicities and angular correlations of soft particles
	can retain information about the production mechanism even in the absence of
	well-separated jets.
	
	A particularly interesting example arises from nonperturbative transitions in
	quantum chromodynamics (QCD). The 't Hooft interaction associated with fermion
	zero modes allows instanton transitions to produce multiple quark--antiquark pairs
	\cite{tHooft}, which, together with additional gluons, can give rise to nearly
	isotropic hadronic final states \cite{Khoze,Amoroso}. ATLAS recently searched for
	this signature using \(1.6\,\mathrm{nb}^{-1}\) of proton--proton data
	at \(\sqrt{s}=13\,\mathrm{TeV}\), collected with little pileup (additional
	collisions in the same bunch crossing). The analysis reports an excess of
	\(3.5\sigma\) over the minimum-bias background hypothesis, which describes
	ordinary hadronic events selected with minimal restrictions on the collision.
	For the nominal instanton signal model, the fitted visible cross section is
	\(2.4\pm0.7\,\mub\) \cite{ATLASinst}.
	
	Similar topologies may arise in a confining dark sector, where dark quarks
	fragment into dark hadrons that can decay promptly into Standard Model particles
	\cite{Knapen,Albouy,CMSsuepFirst}. Searches for soft unclustered energy patterns
	have explored higher mediator masses \cite{ATLASsuep,CMSsuepScouting}, while
	semivisible-jet searches probe scenarios containing stable dark hadrons
	\cite{Cohen,CMSsvj}. Stable states may also contribute to dark matter. The
	low-mass ATLAS search probes a complementary regime of modest charged-track
	transverse energy.
	
	In this work, we ask whether perturbative portals to a confining dark sector can
	produce the rate required by ATLAS. We calculate scalar and pseudoscalar
	gluon-fusion rates at next-to-leading order (NLO) in QCD and compare the required
	couplings with those generated by heavy colored particles. We also consider direct
	quark production, finite-width resonances, and colored exchange. Simplified
	dark-hadron kinematics allow us to examine the charged-track acceptance separately
	from the response of the experimental event classification, while ordinary
	soft-QCD correlations provide a
	further possible source of the excess.
	
	The paper is organized as follows. In Sec.~\ref{sec:atlas},
	we discuss the ATLAS analysis and establish the production-rate
	requirements. In Sec.~\ref{sec:rate}, we derive the constraints
	on gluon portals, while in Sec.~\ref{sec:alternatives} we extend
	the analysis to alternative production mechanisms.
	Section~\ref{sec:kinematics} is devoted to the kinematic properties
	of dark showers, followed by a discussion of soft-QCD correlations
	and possible experimental tests in Sec.~\ref{sec:soft-qcd}.
	We conclude in Sec.~\ref{sec:conclusions}, while the Appendices
	collect the technical details of the calculations and address
	the connection between QCD instanton transitions and axion physics.
	
	\section{The visible rate in the ATLAS analysis}
	\label{sec:atlas}
	
	The visible rate depends on the charged particles retained by the ATLAS selection
	rather than on the inclusive partonic cross section alone. The reconstructed
	trajectories of charged particles (tracks) must have transverse momentum
	\(p_T>0.5\,\GeV\) and pseudorapidity \(\lvert\eta\rvert<2.5\),
	where \(\eta=-\ln\tan(\theta/2)\) and \(\theta\) is the polar angle relative to
	the beam. Events must satisfy \(10<S_T<20\,\GeV\), with \(S_T=\sum_{\rm trk}p_T\)
	the scalar sum over accepted tracks. To suppress secondary tracks, ATLAS requires
	transverse and longitudinal impact parameters relative to the beamline and primary
	vertex, respectively, of \(\lvert d_0^{\mathrm{BL}}\rvert<1.5\,\mathrm{mm}\) and
	\(\lvert z_0^{\mathrm{PV}}\sin\theta\rvert<1.5\,\mathrm{mm}\) \cite{ATLASinst}.
	
	To distinguish event topologies, ATLAS combines the charged-track multiplicity
	\(N_{\mathrm{trk}}\) and \(S_T\) with the mean pseudorapidity
	\(\langle\eta\rangle\), mean absolute pair separation
	\(\langle|\Delta\eta|\rangle\), and standard deviation of the azimuthal
	separations \(\sigma(\Delta\phi)\). A classifier maps these observables onto
	a score characterizing how closely an event resembles the simulated instanton
	signal. ATLAS constructs two such scores with reduced correlations for the
	background. Thresholds on the two scores define four regions: \(A\), where
	both thresholds are satisfied, and the sidebands \(B\), \(C\), and \(D\).
	If the background scores are statistically independent, the background yield in
	\(A\) is the product of the yields in \(B\) and \(C\) divided by that in \(D\).
	This is the principle of the ABCD method. Departures from this factorization
	(nonclosure) are corrected by weighting events in \(A\) with the ratio of the
	ABCD-predicted to the actual simulated background yield in each bin. A likelihood
	fit compares observed and predicted bin yields in the signal region (SR) and
	control regions within \(A\). ATLAS also examines event sphericity, which characterizes the isotropy of
	the particle momenta \cite{ATLASinst}.
	
	The nominal instanton sample, simulated with the Sherpa event generator, contains \(u\bar u\,d\bar d\,s\bar s\,c\bar
	c\) and additional gluons, with partonic invariant mass \(M_{\mathcal
		I}>20\,\GeV\). Between 20 and \(50\,\GeV\), the mean inverse instanton size
	\(\langle1/\rho\rangle\), which sets the characteristic semiclassical momentum
	scale, ranges from 1.6 to \(3.1\,\GeV\). The low-mass threshold reflects the
	increasing uncertainty of the semiclassical calculation; its normalization also
	depends strongly on the scale choice \cite{Khoze,ATLASinst}.
	
	\begin{table}[tb]
		\caption{\label{tab:atlas} Inputs from the ATLAS search
			\cite{ATLASinst}. The signal-region efficiency is conditional
			on the \(S_T\) selection and includes the ABCD nonclosure
			weights used in the analysis.}
		\begin{ruledtabular}
			\begin{tabular}{lc}
				Quantity & Value \\
				\hline
				Integrated luminosity & \(1.6\,\mathrm{nb}^{-1}\) \\
				Nominal \(\sigma_{\mathcal I}(M_{\mathcal I}>20\,\GeV)\)
				& \(0.23\,\mathrm{mb}\) \\
				Acceptance times efficiency of \(S_T\) selection & \(7.4\%\) \\
				Weighted signal-region efficiency after \(S_T\) cut & \(6.1\%\) \\
				Fitted signal strength \(\mu_{\mathcal I}\) & \(2.3\pm0.6\) \\
				Fitted visible cross section & \(2.4\pm0.7\,\mub\) \\
				Observed visible upper limit at \(95\%\) CL & \(3.51\,\mub\) \\
			\end{tabular}
		\end{ruledtabular}
	\end{table}
	
	To obtain the nominal visible cross section, we multiply the inclusive instanton
	rate by the acceptance times efficiency for the \(S_T\) selection (\(7.4\%\)) and
	the conditional, ABCD-weighted signal-region efficiency (\(6.1\%\)) in
	Table~\ref{tab:atlas},
	\begin{equation}
		\sigmaVis^{\mathcal I,\mathrm{nom}}
		\simeq (0.23\,\mathrm{mb})(0.074)(0.061)
		\simeq 1.04\,\mub .
		\label{eq:inst-visible}
	\end{equation}
	The fitted signal strength \(\mu_{\mathcal I}=2.3\pm0.6\) rescales this prediction
	to \(2.4\pm0.7\,\mub\), with the experimental uncertainty dominated by the
	background estimate \cite{ATLASinst}.
	
	The observed upper limit of \(3.51\,\mub\) at the \(95\%\) confidence level (CL),
	obtained with the modified frequentist \(\mathrm{CL}_s\) method
	\cite{ATLASinst,ReadCLs}, corresponds to approximately \(3.4\) times
	Eq.~\eqref{eq:inst-visible}, or \(\sigma_{\mathcal
		I}^{95}\simeq0.78\,\mathrm{mb}\) for the nominal spectrum with \(M_{\mathcal
		I}>20\,\GeV\).
	
	Since instanton and dark-shower events can populate the classifier plane
	differently even at equal selected rates, a two-component fit generally requires
	separate signal templates, i.e., the predicted distributions of the two signals
	across the classifier bins. Schematically, the expected yield in bin \(i\) is
	\begin{equation}
		\lambda_i=b_i(\boldsymbol\nu)
		+{\cal L}_{\mathrm{int}}
		\left[\sigmaVis^{\mathcal I}t_i^{\mathcal I}(\boldsymbol\nu)
		+\sigmaVis^{D}t_i^{D}(\boldsymbol\nu)\right] ,
		\label{eq:fit}
	\end{equation}
	where \({\cal L}_{\mathrm{int}}\) is the integrated luminosity, \(b_i\) the
	background yield, and \(\boldsymbol\nu\) the parameters describing systematic
	uncertainties. Profiling these uncertainties amounts to maximizing the likelihood
	with respect to \(\boldsymbol\nu\) at fixed signal normalizations. The index \(j=\mathcal I,D\) labels the instanton and dark
	components, respectively, with visible cross sections \(\sigmaVis^j\) and
	dimensionless templates \(t_i^j\). For a weighted signal-region cross section the
	template is normalized to unity over that region. Equation~\eqref{eq:fit} describes the fitted bins in \(A\); signal yields in the sidebands enter the background construction described below.
	
	If the two components add incoherently and have identical responses both in the
	fitted bins and in the sideband background construction, only their summed
	normalization is constrained. Nonnegativity of both rates then implies
	\begin{equation}
		\sigmaVis^{D}\leq 3.51\,\mub .
		\label{eq:recast-bound}
	\end{equation}
	The central fitted normalization is likewise \(2.4\,\mub\) under this assumption.
	Separating the components requires distinguishable templates or an independent
	rate measurement; a different dark response requires a dedicated fit.

	\subsection{Signal response in the ABCD plane}
	\label{subsec:abcd}
	
	Signal leakage into the ABCD sidebands changes the background prediction itself, and hence the residual attributed to signal.
	
	To quantify this effect, consider a bin \((i,j)\) in region \(A\)
	of the two-dimensional classifier plane. The corresponding
	ABCD background estimate is \(B_iC_j/D\), where \(B_i\) and
	\(C_j\) denote the yields in the associated sideband bins,
	\(D\) is the yield in the normalization region, and \(i,j\)
	label the bins of the two classifiers. An additional process
	contributes yields \(s^A_{ij}\), \(s_i^B\), \(s_j^C\), and \(s^D\)
	to the four regions. We denote by \(w_{ij}\) the nonclosure
	correction applied to the yield in region \(A\) and keep these
	weights fixed at their nominal values.
	
	When the additional contributions are small compared with
	the corresponding sideband backgrounds, their effect can be
	obtained by expanding the difference between the weighted
	yield in region \(A\) and the ABCD prediction to first order
	in the signal yields. The resulting change in the residual is
	\begin{align}
		r_{ij}
		&=w_{ij}s^A_{ij}
		-\frac{C_j}{D}s_i^B-\frac{B_i}{D}s_j^C
		+\frac{B_iC_j}{D^2}s^D
		+O(s^2).
		\label{eq:abcd-response}
	\end{align}
	The first term represents the direct signal contribution,
	whereas events entering regions \(B\) and \(C\) increase the
	sideband prediction and consequently reduce the residual.
	Conversely, contamination of region \(D\) decreases the
	predicted background through its normalization, giving a
	positive contribution. The relative importance of these
	terms depends on how the additional process populates the
	classifier plane.
	
	Equation~\eqref{eq:abcd-response} gives the response at fixed background and nonclosure weights. A fit to a new signal uses its yields throughout the ABCD plane and profiles the systematic uncertainties.
	
	\section{Production of a low-mass dark shower}
	\label{sec:rate}
	
	A confining dark sector can produce a large multiplicity of soft
	hadrons, but a collider signal also requires an interaction through
	which ordinary partons create the dark states. As a minimal
	production mechanism, we introduce a CP-even scalar \(S\), singlet
	under the Standard Model gauge group, that couples to QCD gluons
	and to fermions of the confining dark sector,
	\begin{equation}
		{\cal L}_{\mathrm{portal}}\supset
		\frac{g_{Sg}}{4}S G^A_{\mu\nu}G^{A\mu\nu}
		-y_D S\sum_{j=1}^{n_D}\overline Q_{Dj}Q_{Dj}.
		\label{eq:portal}
	\end{equation}
	Here \(G^A_{\mu\nu}\) is the QCD field-strength tensor, with
	\(A\) a color-adjoint index, and \(g_{Sg}\) is a coupling of
	mass dimension \(-1\). The fields \(Q_{Dj}\), with
	\(j=1,\ldots,n_D\), are \(n_D\) dark-quark flavors charged
	under the hidden confining gauge group but neutral under QCD
	color; \(y_D\) denotes their scalar Yukawa coupling. The
	interaction with gluons produces \(S\) in ordinary collisions,
	whereas the Yukawa interaction allows it to decay into dark
	states. Because the formation of dark hadrons depends on the
	confining dynamics, we describe the inclusive decay into the
	dark sector by a partial width \(\Gamma_D\), rather than
	assigning a perturbative quark-level width throughout the
	parameter range.
	
	For the dark shower to leave charged tracks, some of the
	resulting hadrons must decay into Standard Model particles.
	Such decays can be mediated by an additional portal, for
	example through a kinetically mixed dark vector. Other
	states may remain stable, as can occur for the lightest dark
	baryon when dark baryon number is conserved
	\cite{Albouy,Cohen,CMSsvj}. Stable particles reduce the visible
	energy and may generate missing momentum; whether they also
	constitute cosmological dark matter depends on the separate
	relic-abundance calculation.
	
	\subsection{The rate required by the excess}
	
	The scalar must decay into the dark sector and its decay products must satisfy the
	experimental selection. In the response convention of Sec.~\ref{sec:atlas}, the
	visible cross section is
	\begin{equation}
		\sigmaVis^{D}
		= \sigma(pp\to S)\,\Br(S\to\mathrm{dark})\,A_D\epsilon_D .
		\label{eq:dark-visible}
	\end{equation}
	Here \(\sigma(pp\to S)\) is the inclusive production cross section,
	\(\Br(S\to\mathrm{dark})\) the dark branching fraction, and \(A_D\epsilon_D\) the
	product of kinematic and geometric acceptance \(A_D\) and the remaining
	reconstruction, classifier and ABCD factors \(\epsilon_D\). We use unit weighted response as a favorable reference for the production-rate comparisons below. Unlike the unweighted acceptance, the effective response depends on the bin weights and may exceed unity for other classifier distributions.
	
	If a dark process has the same response throughout the fitted
	regions as the nominal instanton template, it can contribute
	to the fitted excess with a common normalization. Denoting by
	\(F\), with \(0\leq F\leq1\), the fraction of the fitted
	excess assigned to the dark process, its required production
	rate satisfies
	\begin{equation}
		\sigma(pp\to S)\Br(S\to\mathrm{dark})
		\simeq \frac{F(2.4\pm0.7)\,\mub}{A_D\epsilon_D}.
		\label{eq:required}
	\end{equation}
	For the central value of the ATLAS excess and \(F=1\),
	a response factor \(A_D\epsilon_D=0.10\) requires a dark
	production rate of \(24\,\mub\); at \(A_D\epsilon_D=0.01\)
	this rises to \(240\,\mub\). The latter response would
	also translate the conditional visible limit in
	Eq.~\eqref{eq:recast-bound} into an upper bound of
	\(0.35\,\mathrm{mb}\) on the production rate. These values
	are illustrative assumptions about the experimental response,
	not efficiencies calculated for a specific dark shower.
	
	The size of the required rate already disfavors a familiar
	production mechanism. At \(13\,\mathrm{TeV}\), the inclusive
	Standard Model Higgs cross section is approximately
	\(55.6\,\mathrm{pb}\) \cite{CMSHiggs}, so the ATLAS luminosity
	of \(1.6\,\mathrm{nb}^{-1}\) would yield only \(0.089\)
	Higgs bosons on average even before accounting for branching
	fractions and selection losses. The fitted visible excess
	corresponds to a cross section about \(4.3\times10^4\) times
	larger. Consequently, exotic decays of an on-shell
	\(125\,\GeV\) Higgs produced at its Standard Model rate
	cannot account for the excess. A lighter scalar with direct
	gluon-fusion production must instead be assessed using its
	own production coupling and decay width.
	
	\subsection{An upper bound at fixed mediator width}
	
	For a narrow scalar, gluon fusion and decay into two gluons are governed by the
	same matrix element, so the production rate can be expressed through
	\(\Gamma_{gg}\equiv\Gamma(S\to gg)\) \cite{Singlet}. QCD factorization
	separates the nonperturbative parton distributions in the protons from the
	short-distance partonic cross section, which is calculated perturbatively.
	Folding the inverse decay with the gluon distributions gives the dimensionless
	luminosity
	\begin{align}
		\tau &=\frac{M_S^2}{s},\nonumber\\
		{\cal G}_{gg}(\tau,\mu_F)
		&=\tau\int_\tau^1\frac{\dd x}{x}\,
		g(x,\mu_F)\,g(\tau/x,\mu_F),
		\label{eq:lumi}
	\end{align}
	where \(M_S\) is the scalar mass, \(s\) the squared proton--proton center-of-mass
	energy, and \(x\) the fraction of the proton longitudinal momentum carried by
	the gluon. The function \(g(x,\mu_F)\) is the gluon parton distribution function
	(PDF), evaluated at the factorization scale \(\mu_F\), which separates the
	long- and short-distance contributions. Equation~\eqref{eq:portal} gives the leading-order width
	\(\Gamma_{gg}=\lvert g_{Sg}\rvert^2M_S^3/(8\pi)\). Including the dark branching
	fraction \(\Gamma_D/\Gamma_S\) and the experimental response yields
	\begin{equation}
		\sigmaVis^{D} =
		A_D\epsilon_D\,\frac{\pi^2}{8 M_S^3}\,
		{\cal G}_{gg}(\tau,\mu_F)\,
		\frac{\Gamma_{gg}\Gamma_D}{\Gamma_S},
		\label{eq:nwa}
	\end{equation}
	Here \(\Gamma_S\) is the total width and \(\Gamma_D\) the inclusive dark width.
	Since increasing the production coupling also opens ordinary hadronic decays, the
	nonnegative partial widths obey \(\Gamma_{gg}+\Gamma_D\leq\Gamma_S\), and hence
	\begin{equation}
		\frac{\Gamma_{gg}\Gamma_D}{\Gamma_S}
		\leq\frac{\Gamma_S}{4}.
		\label{eq:width}
	\end{equation}
	Equality holds for \(\Gamma_{gg}=\Gamma_D=\Gamma_S/2\), with no other decay
	channels. Thus Eq.~\eqref{eq:nwa} can reach a specified visible rate only if
	\begin{equation}
		{\cal G}_{gg}(\tau,\mu_F)
		\geq \frac{32 M_S^2\,\sigmaVis^{D}}
		{\pi^2(A_D\epsilon_D)(\Gamma_S/M_S)} .
		\label{eq:lumi-bound}
	\end{equation}
	In natural units, \(1\,\GeV^{-2}=389.38\,\mub\).
	For example, at \(M_S=50\,\GeV\),
	\(\Gamma_S/M_S=0.05\), and \(A_D\epsilon_D=0.10\),
	the central visible rate \(2.4\,\mub\) requires
	\({\cal G}_{gg}\gtrsim1.0\times10^4\) at leading order.
	If the dark sector is assigned only a fraction \(F\) of the
	excess, this minimum luminosity scales proportionally to \(F\).
	
	This leading-order requirement assumes a narrow resonance. A broad mediator
	instead samples a range of invariant masses over which the effective interaction
	must remain applicable.
	
	\subsection{A numerical bound for narrow gluon-portal scalars}
	\label{subsec:rate-scan}
	
	We consider narrow scalars with \(30\leq M_S/\GeV\leq75\) and
	\(\Gamma_S/M_S\leq0.01\), assuming an open dark channel with slowly varying
	branching fraction across the pole. We first impose the effective-theory range
	\(\lvert g_{Sg}^{(0)}(M_S)\rvert\leq g_{\max}=1\,\mathrm{TeV}^{-1}\), where the
	superscript \((0)\) denotes the leading coefficient before finite virtual matching
	corrections. The explicit heavy-fermion realization below yields a tighter bound.
	We use \(\alpha_s=g_s^2/(4\pi)\), with \(g_s\) the QCD gauge coupling.
	
	Substituting the gluonic width into Eq.~\eqref{eq:nwa} and factoring out the dark
	branching fraction and response gives the leading-order (LO) inclusive rate,
	\begin{equation}
		\sigma_{\mathrm{LO}}(pp\to S)
		=\frac{\pi}{64}\lvert g_{Sg}^{(0)}(\mu_R)\rvert^2
		{\cal G}_{gg}(\tau,\mu_F).
		\label{eq:ggf-lo}
	\end{equation}
	Here \(\mu_R\) is the renormalization scale at which the
	effective coupling is evaluated, while \(\mu_F\) enters
	the parton luminosity defined in Eq.~\eqref{eq:lumi}.
	To obtain the next-to-leading-order (NLO) prediction,
	we include virtual corrections and the real-emission
	\(gg\), \(gq\), and \(q\bar q\) channels in the
	heavy-fermion effective theory
	\cite{SpiraGGF,DjouadiHiggs}. Parton distributions are
	taken from CT18NLO and MSHT20 NLO \cite{CT18,MSHT20},
	with numerical evaluation through LHAPDF \cite{LHAPDF6}.
	At fixed mass and scales, the cross sections at both
	orders remain proportional to
	\(\lvert g_{Sg}^{(0)}(M_S)\rvert^2\).
	
	At fixed mass the largest inclusive rate occurs at \(g_{\max}\). We set the dark
	branching fraction to unity to bound the production into dark states, even though
	nonzero \(\Gamma_{gg}\) prevents exact saturation. For the nominal ATLAS template,
	the weighted-to-unweighted signal-region efficiency ratio is \(6.1/15\simeq0.41\)
	\cite{ATLASinst}. A dark signal with the same conditional shape within the signal
	region has the same mean weight, irrespective of its overall migration
	probability. Taking unit weighted response for a more generous comparison with
	\(\sigma_{\rm exc}=2.4\pm0.7\,\mub\) gives
	\begin{equation}
		F\ \leq\ F_{\mathrm{max}}(M_S)
		=\frac{\sigma_{\mathrm{NLO}}(pp\to S;\,g_{\max})}
		{\sigma_{\rm exc}} .
		\label{eq:nlo-ceiling}
	\end{equation}
	Appendix~\ref{app:rate} details the scale and PDF variations entering this production-rate bound.
	
	\begin{figure}[tb]
		\centering
		\includegraphics[width=\columnwidth]{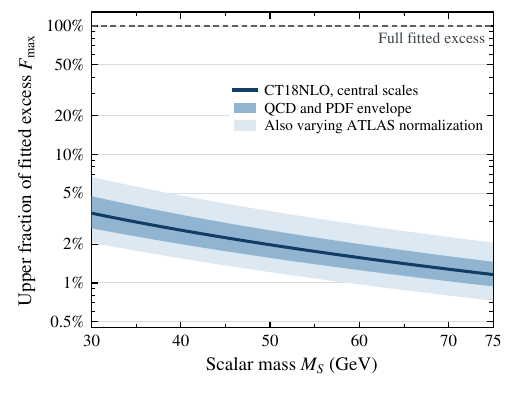}
		\caption{\label{fig:shower-rate} Ratio of the maximum inclusive rate of the specified narrow
			scalar portal to the fitted ATLAS excess, at unit weighted response;
			this is a production-rate comparison, \emph{not} an experimental exclusion contour.
			The coupling satisfies
			\(\lvert g_{Sg}^{(0)}(M_S)\rvert\leq1\,\mathrm{TeV}^{-1}\),
			and the prediction assumes unit dark branching fraction and
			weighted response. The central curve uses CT18NLO
			with \(\mu_R=\mu_F=M_S\). The darker band includes scale,
			PDF, and \(\alpha_s\) variations; the lighter band also
			varies the fitted ATLAS normalization \(2.4\pm0.7\,\mub\).
			The horizontal dashed line denotes the full fitted excess,
			not a confidence-level boundary.}
	\end{figure}
	
	As shown in Fig.~\ref{fig:shower-rate}, the inclusive
	production rate decreases across the mass range. At
	\(M_S=30,\ 50,\) and \(75\,\GeV\), the central cross
	sections are \(83.8,\ 47.6,\) and \(27.9\,\mathrm{nb}\),
	corresponding to \(3.49\%,\ 1.98\%,\) and \(1.16\%\)
	of the central fitted excess. The central gluon luminosity
	at \(50\,\GeV\) is \({\cal G}_{gg}=9.77\times10^2\).
	
	\paragraph{Independent check of the inclusive rate.}
	We recalculated the scalar rate with the coefficient functions of
	Ref.~\cite{CataniGGFCrossCheck}, an independent interpolation of the
	central LHAPDF grids, and adaptive integration in \(\ln z\), where
	\(z=M_S^2/\hat s\). For \(g_{Sg}^{(0)}(M_S)=1\,\mathrm{TeV}^{-1}\)
	and \(\mu_R=\mu_F=M_S\), the results in
	Table~\ref{tab:atlasnew-nlo} reproduce the central CT18NLO rates quoted
	above to their displayed precision. At \(M_S=50\,\GeV\), the independent
	calculation gives \({\cal G}_{gg}=976.61\) and
	\(\sigma_{\mathrm{NLO}}=47.56\,\mathrm{nb}\).
	The central MSHT20 NLO set gives \(47.59\,\mathrm{nb}\). Varying the
	scales over the seven pairs used in the main calculation gives
	\(38.80\)--\(59.76\,\mathrm{nb}\) at this mass with the central CT18NLO
	member. Both orders in the table use the same NLO PDFs and the same
	input coupling. Their ratio therefore isolates the change from the
	hard-scattering coefficients. Appendix~\ref{app:atlasnew-kernel}
	gives the details of the independent convolution.

	\begin{table}[tb]
	\centering
	\caption{Independent calculation of the inclusive scalar rate at
	\(\sqrt{s}=13\,\mathrm{TeV}\) with CT18NLO,
	\(g_{Sg}^{(0)}(M_S)=1\,\mathrm{TeV}^{-1}\), and
	\(\mu_R=\mu_F=M_S\).}
	\label{tab:atlasnew-nlo}
	\begin{ruledtabular}
	\begin{tabular}{rrrr}
	\(M_S\) (GeV) & \(\sigma_{\mathrm{LO}}\) (nb)
	& \(\sigma_{\mathrm{NLO}}\) (nb) & \(K\) \\
	\hline
	30 & 30.34 & 83.78 & 2.762 \\
	50 & 18.67 & 47.56 & 2.548 \\
	75 & 11.52 & 27.86 & 2.419 \\
	\end{tabular}
	\end{ruledtabular}
	\end{table}

	Even selecting the largest production rate in the full
	theory envelope, \(113.7\,\mathrm{nb}\) at
	\(30\,\GeV\), and the lower fitted normalization
	\(1.7\,\mub\) gives only
	\(F_{\mathrm{max}}\simeq6.69\%\). The inclusive rate is
	therefore smaller than the favorable target by a factor
	of about 15, before accounting for dark branching and
	selection losses. With the nominal conditional signal-region shape and unit raw acceptance, this ratio decreases to approximately \(2.72\%\).
	
	\subsection{Required coupling and heavy-fermion matching}
	\label{subsec:matching}
	\label{subsec:heavy-fermions}
	
\begin{figure}[tb]
		\centering
		\includegraphics[width=\columnwidth]{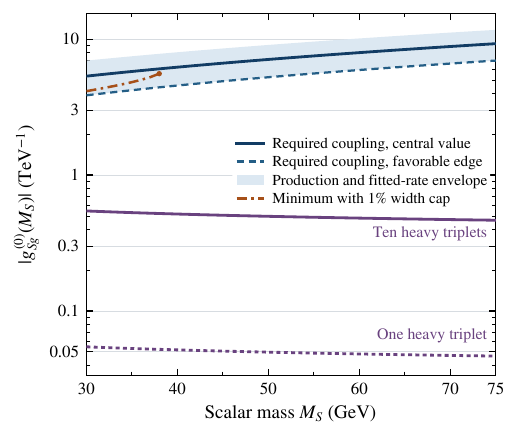}
		\caption{\label{fig:uv-coupling} Required and obtainable
			gluonic couplings. The solid blue curve uses the central
			fitted rate and central CT18NLO scales. The blue band
			combines the NLO production envelope with the quoted
			uncertainty on the fitted ATLAS rate. Its dashed lower
			edge is the most favorable requirement at unit dark
			branching fraction and efficiency. The dash-dotted curve
			also accounts for the hadronic width with
			\(\Gamma_S/M_S\leq0.01\) and unit efficiency. It is shown
			at masses with a solution in that width-constrained
			calculation. The purple curves are the one- and ten-triplet
			ceilings with \(M_i\geq1\,\mathrm{TeV}\) and
			\(\lvert y_i\rvert\leq\sqrt{4\pi}\).}
	\end{figure}

	Because the production rate scales quadratically with the
	gluonic coupling, the deficit found above determines the
	coupling required to match the ATLAS normalization. This
	provides a direct test of a microscopic origin of the
	operator in Eq.~\eqref{eq:portal}. Let
	\(\sigma_{\mathrm{ref}}(M_S)\) denote the inclusive NLO
	production cross section calculated at the reference
	coupling \(g_{\rm ref}=1\,\mathrm{TeV}^{-1}\). If the dark
	signal is to account for the full fitted excess with the
	same classifier response as the nominal instanton signal,
	its effective coupling must satisfy
	\begin{equation}
		\lvert g_{Sg}^{(0)}(M_S)\rvert
		\ge g_{\rm ref}
		\sqrt{\frac{\sigma_{\rm exc}}
			{\sigma_{\mathrm{ref}}(M_S)\,\Br(S\to\mathrm{dark})\,A_D\epsilon_D}} .
		\label{eq:required-coupling}
	\end{equation}
	The most favorable requirement in Fig.~\ref{fig:uv-coupling}
	uses unit dark branching fraction and response, the lower
	fitted normalization \(\sigma_{\rm exc}=1.7\,\mub\),
	and the upper NLO production envelope. The resulting
	minimum coupling increases from \(3.87\,\mathrm{TeV}^{-1}\)
	at \(30\,\GeV\) to \(5.26\,\mathrm{TeV}^{-1}\) at
	\(50\,\GeV\) and \(6.97\,\mathrm{TeV}^{-1}\) at
	\(75\,\GeV\). With the central fitted excess and central
	CT18NLO production rates, the corresponding values are
	\(5.35,\ 7.10,\) and \(9.28\,\mathrm{TeV}^{-1}\).
	Any realistic loss of dark branching fraction or
	experimental response raises the required coupling.
	
	A concrete origin of the gluonic operator is a loop of
	heavy colored fermions. We therefore introduce \(N_Q\)
	vectorlike Dirac fields
	\(Q_i\sim(\mathbf{3},\mathbf{1})_{-1/3}\), where the
	entries denote the representations under
	\(SU(3)_c\times SU(2)_L\times U(1)_Y\). Each \(Q_i\)
	is a color triplet and weak singlet of hypercharge
	\(Y=-1/3\), so its electric charge is
	\(T_3+Y=-1/3\), with \(T_3\) the third weak-isospin
	generator. Their masses and scalar Yukawa interactions
	are described by
	\begin{equation}
		{\cal L}_{Q}=\sum_{i=1}^{N_Q}
		\overline{Q}_i\bigl(i\!\not\!D-M_i-y_i S\bigr)Q_i .
		\label{eq:vlq-lagrangian}
	\end{equation}
	In Eq.~\eqref{eq:vlq-lagrangian}, \(M_i\) and \(y_i\)
	are the mass and scalar Yukawa coupling of the \(i\)-th
	heavy fermion, and \(D_\mu\) is its Standard Model
	covariant derivative. These fields carry ordinary color,
	unlike the dark quarks \(Q_{Dj}\) in
	Eq.~\eqref{eq:portal}; their loop generates the gluonic
	portal without requiring the dark quarks themselves to
	couple to QCD. We neglect Higgs--singlet mixing in the
	scalar production amplitude. Small mixings between the
	heavy fields and ordinary down-type quarks can permit
	their decays without materially affecting the gluon-fusion
	rate considered here.
	
	Below the heavy-fermion thresholds, the loop can be
	represented by the local operator in Eq.~\eqref{eq:portal}.
	The scalar dependence of the fermion mass, \(M_i+y_iS\),
	then determines the effective gluonic coupling through the
	heavy-particle low-energy theorem
	\cite{HiggsLET,DjouadiHiggs}. Retaining the finite-mass
	form factor, the on-shell one-loop coefficient is
	\begin{align}
		g_{Sg}^{(0)}(M_S)
		&=\frac{\alpha_s^{(5)}(M_S)}{3\pi}
		\sum_{i=1}^{N_Q}\frac{y_i}{M_i}\,{\cal F}(\tau_i), \nonumber\\
		{\cal F}(\tau)
		&=\frac{3}{2\tau^2}\left[\tau+(\tau-1)
		\arcsin^2\!\sqrt{\tau}\right] .
		\label{eq:uv-match}
	\end{align}
	Here \(\tau_i=M_S^2/(4M_i^2)\), \(M_i\) is the heavy pole mass, and \(y_i\) is the
	real Yukawa coupling at the matching scale, defined in the on-shell QCD
	renormalization convention for the ratio \(y_i/M_i\). The bound below
	is imposed on that coupling; a Yukawa defined in the \(\overline{\mathrm{MS}}\)
	scheme would require a consistent finite conversion of the ratio. The five-flavor
	coupling \(\alpha_s^{(5)}\) is evaluated after decoupling the heavy fields. The
	form factor \({\cal F}(\tau)\) approaches unity for \(M_i\gg M_S\); for
	\(M_i\geq1\,\mathrm{TeV}\), its deviation is below \(0.033\%\) throughout the
	scan.
	
	The maximum loop contribution depends on both the number
	of colored fermions and how strongly they couple to \(S\).
	We restrict the family to \(M_i\geq1\,\mathrm{TeV}\)
	and \(\lvert y_i\rvert^2/(4\pi)\leq1\), allowing each
	Yukawa coupling to approach the stated perturbative bound.
	Increasing \(N_Q\), however, also changes the running of
	the QCD coupling. Above all heavy thresholds, where the
	six Standard Model quarks and the new triplets are active,
	the one-loop coefficient is
	\(\beta_0=11-\frac{2}{3}(6+N_Q)\), defined by
	\(\dd\alpha_s/\dd\ln\mu^2=-\beta_0\alpha_s^2/(4\pi)+\cdots\)
	\cite{PDGQCD}. Maintaining one-loop asymptotic freedom,
	\(\beta_0>0\), therefore requires \(N_Q\leq10\).
	This condition restricts the class of perturbative
	ultraviolet completions under consideration; the mass
	and Yukawa limits further determine its maximal portal
	coupling.
	
	The maximal coupling in Eq.~\eqref{eq:uv-match} follows
	by taking the heavy masses at their lower bound, saturating the allowed Yukawa
	magnitudes, and choosing their signs so that the loop
	amplitudes add constructively. Using the upper
	\(\alpha_s\) variation specified in Appendix~\ref{app:rate},
	one triplet with \(M_1=1\,\mathrm{TeV}\) and \(y_1=1\)
	contributes \(0.0131\)--\(0.0154\,\mathrm{TeV}^{-1}\)
	over the scalar-mass range. Raising its Yukawa coupling
	to the chosen limit gives
	\(0.0465\)--\(0.0545\,\mathrm{TeV}^{-1}\), while ten
	such triplets generate at most
	\(0.465\)--\(0.545\,\mathrm{TeV}^{-1}\).
	
	The ten-triplet ceiling in Fig.~\ref{fig:uv-coupling} falls at least a factor of
	seven below the most favorable required coupling. At the upper edge of the NLO
	envelope the largest inclusive rate is \(33.7\,\mathrm{nb}\), at \(M_S=30\,\GeV\).
	Relative to the favorable \(1.7\,\mub\) reference rate this is \(1.98\%\) at unit
	weighted response, or \(0.81\%\) for the nominal conditional signal-region shape
	and unit raw acceptance. The fitted contribution additionally depends on sideband
	migration as in Sec.~\ref{subsec:abcd}.
	
	One might attempt to recover the missing rate by increasing
	the number of colored fermions, but those same fields
	screen the QCD interaction at high energies. Keeping the
	individual mass and Yukawa limits while dropping the
	asymptotic-freedom requirement would demand at least
	71 triplets at \(30\,\GeV\) and 150 at \(75\,\GeV\).
	The corresponding one-loop coefficients are
	\(\beta_0=-40.3\) and \(-93\), respectively, and QCD
	would no longer be asymptotically free above their
	thresholds. For the illustrative choice of degenerate
	thresholds at \(M_Q=1\,\mathrm{TeV}\), the one-loop
	running then develops a formal Landau pole at
	\begin{equation*}
		\Lambda_{\rm LP}\simeq M_Q\exp\!\left[
		\frac{2\pi}{|\beta_0|\alpha_s(M_Q)}\right],
		\qquad (\beta_0<0).
	\end{equation*}
	Here \(\Lambda_{\rm LP}\) is the energy scale at which the
	one-loop running coupling formally diverges. Taking
	\(\alpha_s(1\,\mathrm{TeV})\simeq0.089\), the illustrative
	71- and 150-triplet cases yield
	\(\Lambda_{\rm LP}\simeq5.8\) and \(2.1\,\mathrm{TeV}\),
	respectively. Although threshold dependent, these one-loop estimates indicate a loss of perturbative control close to the heavy-fermion masses. The low-energy effective interaction can still be used below the thresholds, but the specified mass, Yukawa, and asymptotic-freedom conditions already restrict the heavy-triplet contribution well below the ATLAS requirement.
	
	\subsection{The effect of the narrow-width requirement}
	\label{subsec:width-check}
	
	The preceding limits used an ideal dark branching fraction,
	but the gluonic interaction responsible for producing \(S\)
	also gives it a hadronic decay width. Increasing the coupling
	therefore enhances production while reducing the share of a
	fixed total width available for dark decays. This competition
	can be included directly when the scalar is required to
	remain narrow.
	
	We express the squared coupling relative to the reference
	value as
	\(x=\lvert g_{Sg}^{(0)}(M_S)/g_{\rm ref}\rvert^2\)
	and impose the maximum relative width
	\(\delta_{\max}=0.01\). The quantity \(\gamma_{\rm ref}\)
	denotes the inclusive NLO hadronic partial width divided
	by \(M_S\), evaluated at \(g_{\rm ref}\). At fixed
	mass and scales, this partial width scales as \(x\). At
	fixed \(x\),
	the largest dark branching fraction is obtained by assigning
	all width not required by hadronic decays to the dark
	channel and saturating the total-width limit. For
	\(\Gamma_S/M_S\leq\delta_{\max}\) and unit experimental
	response, the resulting upper rate is
	\begin{equation}
		\sigmaVis^D
		\leq \sigma_{\mathrm{ref}}\,x
		\left(1-\frac{\gamma_{\rm ref}}{\delta_{\max}}\,x\right).
		\label{eq:nlo-width-envelope}
	\end{equation}
	The allowed interval
	\(0\leq x\leq\delta_{\max}/\gamma_{\rm ref}\)
	follows from the requirement that the hadronic width not
	exceed the total-width cap. The right-hand side of
	Eq.~\eqref{eq:nlo-width-envelope} is maximal at equal
	hadronic and dark partial widths, giving
	\(\sigma_{\rm ref}\delta_{\max}/(4\gamma_{\rm ref})\).
	The NLO hadronic width and production variations entering
	this comparison are specified in Appendix~\ref{app:rate}.
	
	The finite hadronic branching fraction makes the rate
	requirement more restrictive. With the favorable fitted
	normalization and unit experimental response, the minimum
	required coupling increases to
	\(4.15\,\mathrm{TeV}^{-1}\) at \(30\,\GeV\) and
	\(5.58\,\mathrm{TeV}^{-1}\) at \(38\,\GeV\). For the
	sampled masses from 39 to \(75\,\GeV\), even the maximum
	allowed rate in Eq.~\eqref{eq:nlo-width-envelope} remains
	below \(1.7\,\mub\), regardless of the coupling within
	the stated NLO calculation. At \(50\) and \(75\,\GeV\),
	the corresponding maxima are \(0.77\) and
	\(0.20\,\mub\). The heavy-triplet coupling ceilings
	are already insufficient before this additional
	width-dependent reduction is imposed.

	\section{Alternative production mechanisms}
	\label{sec:alternatives}
	
	The loop suppression of the heavy-triplet portal motivates considering other color
	representations and direct quark production. For comparisons using the nominal
	conditional signal-region (SR) shape, the weighted visible rate is
	\begin{equation}
		\sigmaVis^D=\bar w_{\rm SR}\epsilon_{\rm SR}^{\rm raw}\sigma_D,
		\qquad \bar w_{\rm SR}\simeq\frac{0.061}{0.15}=0.407 ,
		\label{eq:weighted-budget}
	\end{equation}
	where \(\sigma_D\) is the inclusive dark rate and \(\epsilon_{\rm SR}^{\rm raw}\)
	the unweighted fraction of produced events entering the signal region, including
	the track selection. The conditional shape within the SR fixes \(\bar w_{\rm SR}\), independently of the migration probability. The full nominal response also includes the conditional SR fraction of about \(15\%\) after the \(S_T\) cut and the corresponding sideband yields. At unit
	raw acceptance, the central rate requires \(\sigma_D\geq5.90\,\mub\), or
	\(4.18\,\mub\) for the lower fitted normalization; at \(10\%\) raw acceptance it
	requires \(59.0\,\mub\). We also retain the unit-weighted-response comparison of
	Sec.~\ref{subsec:rate-scan}.
	
	\subsection{Other heavy colored particles}
	\label{subsec:heavy-alternatives}
	
	The coupling induced by a heavy colored particle depends on its
	representation under the ordinary QCD gauge group. A larger color
	index enhances the contribution to the scalar--gluon vertex, but
	also increases the screening of the strong coupling. These two
	effects are linked by the heavy-particle low-energy theorem, which
	expresses the effective scalar interaction through the dependence
	of the heavy masses on the field \(S\)
	\cite{HiggsLET,DjouadiMSSMHiggs}. For a color representation
	\(R_i\), let \(T^A\) be its generators and define the index
	\(T(R_i)\) by \(\operatorname{tr}(T^AT^B)=T(R_i)\delta^{AB}\).
	A Dirac fermion in \(R_i\) contributes a positive screening
	magnitude \(\Delta b_i=4T(R_i)/3\) to the one-loop QCD beta
	function, whereas a complex scalar contributes \(T(R_i)/3\)
	and a real scalar contributes half that value. If \(M_i(S)\)
	denotes the field-dependent mass of the corresponding heavy state,
	its contribution to the gluonic interaction at leading order and
	vanishing external momentum can be written as
	\begin{equation}
		g_{Sg}^{(0)}
		=\frac{\alpha_s^{(5)}}{2\pi}\sum_i\Delta b_i\,\kappa_i,
		\qquad
		\kappa_i=\left.\frac{\partial\ln M_i(S)}{\partial S}
		\right|_{S=0}.
		\label{eq:color-budget}
	\end{equation}
	Thus \(\kappa_i\) measures the fractional change of the heavy
	mass induced by a unit change of \(S\), and has inverse-mass
	dimension. For six ordinary quark flavors, maintaining one-loop
	QCD asymptotic freedom in the presence of the new matter requires
	\(\sum_i\Delta b_i<7\). Consequently, imposing
	\(M_i\geq1\,\mathrm{TeV}\) and
	\(\lvert\kappa_i\rvert\leq\sqrt{4\pi}/\mathrm{TeV}\) bounds the
	matching coefficient by \(0.573\,\mathrm{TeV}^{-1}\) over the
	mass interval considered. This envelope uses the high
	\(\alpha_s\) choice and includes the small on-shell form-factor
	corrections, which remain below \(8\times10^{-4}\) for a complex
	scalar loop at these masses. Increasing the color representation
	therefore does not circumvent the bound within the stated cap on
	logarithmic mass derivatives. The numerical coefficient refers to
	the one-loop matching, whereas finite next-to-leading-order (NLO)
	matching terms depend on the heavy-particle content.
	
	A CP-odd mediator offers a second way to change the loop-induced
	vertex, since its fermionic coupling involves the pseudoscalar
	bilinear rather than the scalar density. Let \(P\) couple to the
	heavy triplets of Sec.~\ref{subsec:matching} through
	\(-i y_iP\overline Q_i\gamma_5Q_i\). The anomalous chiral
	rotation of their masses then induces an interaction proportional
	to \(P G^A_{\mu\nu}\widetilde G^{A\mu\nu}/4\), where
	\(\widetilde G^{A\mu\nu}\) is the dual gluon field-strength
	tensor. In the same matching convention, its coefficient is
	\begin{equation}
		g_{Pg}^{(0)}(M_P)
		=\frac{\alpha_s^{(5)}(M_P)}{2\pi}
		\sum_i 2T(R_i)\frac{y_i}{M_i}
		\frac{\arcsin^2\!\sqrt{\tau_i}}{\tau_i}.
		\label{eq:odd-matching}
	\end{equation}
	Here \(\tau_i=M_P^2/(4M_i^2)\), with \(M_P\) denoting the
	pseudoscalar mass. In the heavy-fermion limit this coefficient
	is \(3/2\) times its CP-even counterpart
	\cite{SpiraGGF,DjouadiMSSMHiggs}. Even with ten triplets at the
	same Yukawa cap, the result is
	\(\lvert g_{Pg}^{(0)}\rvert\leq0.818\,\mathrm{TeV}^{-1}\).
	Including the pseudoscalar virtual correction and real emission
	channels at NLO yields at most \(76.6\,\mathrm{nb}\) for unit
	dark branching fraction. This is \(4.5\%\) of the favorable
	ATLAS rate with unit weighted efficiency, reduced to \(1.8\%\)
	when the matched signal-region weight in
	Eq.~\eqref{eq:weighted-budget} is applied with unit raw acceptance.
	
	\subsection{Tree-level production through quarks}
	\label{subsec:vector}
	
	An alternative to gluon fusion is to couple the mediator
	directly to ordinary quarks. This removes the loop suppression,
	although the rate remains limited by the available quark
	luminosities and by the partial widths into the initial and final
	states. Consider a neutral, color-singlet resonance \(R\) with
	mass \(M_R\) and spin \(J\), produced by flavor-diagonal
	quark--antiquark annihilation. The partonic energy is a fraction
	of the proton--proton collision energy, so the hadronic rate
	requires a convolution of the quark and antiquark parton
	distributions. Writing \(\tau=M_R^2/s\), where \(s\) is the
	squared proton--proton center-of-mass energy, we introduce the
	dimensionless quark luminosity
	\begin{align}
		{\cal Q}_q(\tau,\mu_F)
		&=\tau\int_\tau^1\frac{\dd x}{x}
		\big[q(x,\mu_F)\bar q(\tau/x,\mu_F)\nonumber\\
		&\hspace{26mm}+\bar q(x,\mu_F)q(\tau/x,\mu_F)\big].
		\label{eq:q-lumi}
	\end{align}
	Here \(q(x,\mu_F)\) and \(\bar q(x,\mu_F)\) are the quark and
	antiquark distributions for flavor \(q\), \(x\) is the proton
	momentum fraction, and \(\mu_F\) is the factorization scale.
	For massless incoming partons, the inverse-decay relation gives
	the leading-order inclusive dark-sector production rate
	\begin{equation}
		\sigma_D=\frac{4\pi^2(2J+1)}{9M_R^3}\,
		\frac{\Gamma_D}{\Gamma_R}
		\sum_q{\cal Q}_q\,\Gamma_q .
		\label{eq:q-width}
	\end{equation}
	Here \(\Gamma_q\equiv\Gamma(R\to q\bar q)\),
	\(\Gamma_D\equiv\Gamma(R\to\mathrm{dark})\), and \(\Gamma_R\)
	is the total width of the resonance. At fixed \(\Gamma_R\),
	positivity of the partial widths limits the product of the dark
	width and the sum of quark widths to \(\Gamma_R^2/4\). Moreover,
	for a fixed sum of quark widths the luminosity-weighted rate is
	largest when the coupling is concentrated in the flavor with the
	largest quark luminosity. Equal couplings to the five light
	quark flavors instead sample their average luminosity. At fixed
	partial widths a scalar receives a factor of three less Born
	production than a vector because of the spin multiplicity
	\(2J+1\). Such a direct scalar coupling can arise after
	electroweak symmetry breaking from an effective operator
	\(S\overline Q_L\widetilde H u_R/\Lambda\) and its down-type
	counterpart, where \(Q_L\) is a left-handed quark doublet, \(u_R\)
	a right-handed up-type quark, \(\widetilde H=i\sigma_2H^*\)
	the conjugate Higgs doublet (with \(\sigma_2\) the second
	Pauli matrix), and \(\Lambda\) the suppression scale.
	The comparison of scalar and vector spin factors is made at Born
	level for the same partial widths.
	
	To evaluate the vector rate beyond the Born approximation,
	we include the NLO Drell--Yan coefficient functions, together
	with the \(qg\) initial-state channel and the QCD correction to
	the inclusive quark width. Across the considered mass interval,
	the largest rate is obtained when the vector couples to
	\(u\bar u\). Table~\ref{tab:alternatives} shows central values
	at three masses. For \(\Gamma_R/M_R\leq0.01\), the largest rates
	over the mass scan and theory variations are \(0.174\,\mub\)
	for equal couplings to the five quark flavors and
	\(0.371\,\mub\) for the optimized flavor assignment. Relative
	to the favorable fitted rate \(1.7\,\mub\), these correspond to
	at most \(10.3\%\) and \(21.8\%\) with unit weighted efficiency,
	or \(4.2\%\) and \(8.9\%\) with the nominal weight and unit raw
	signal-region acceptance. The size of the deficit also indicates
	where the narrow-width approximation ceases to serve the
	rate comparison: formally extending its scaling at
	\(M_R=30\,\GeV\) requires a width of at least \(4.6\%\) for
	unit weighted efficiency and \(11.3\%\) for the nominal weight
	with unit raw acceptance. We therefore examine the finite-width
	spectrum below rather than treating these extrapolations as
	narrow-resonance predictions.
	
	The choice of quark couplings also determines which gauge
	realizations can support the rate. A leptophobic vector coupled
	to baryon number has a universal quark current at tree level,
	but a consistent gauge completion must cancel its mixed anomalies
	through additional matter \cite{DobrescuFrugiuele,BaryonicUV}.
	ATLAS photon-recoil searches constrain hadronic resonances
	between 20 and \(100\,\GeV\) for a specified spin-one signal
	\cite{ATLASphotonDijet}; transferring these constraints to
	different quark charges, widths, or dark branching fractions
	requires the appropriate hadronic response. A flavor-optimized
	current likewise specifies a production envelope rather than a
	complete anomaly-free gauge model.
	
	A vector coupled to the difference of baryon and lepton numbers,
	\(B-L\), provides a contrasting realization because it also has
	leptonic decay channels. With heavy right-handed neutrinos and
	vanishing kinetic mixing, about \(27\%\) of its Standard Model
	decay width is hadronic at Born level over the mass interval
	considered. For the same total width, optimization of the dark
	partial width consequently gives about \(27\%\) of the universal
	leptophobic rate. Its charged-lepton modes also connect the
	scenario to low-mass dimuon searches \cite{CMSdimuon}.
	
	A related possibility is to produce dark particles through
	exotic decays of an electroweak boson already present in the
	Standard Model. The available rate is then bounded by the
	production rate of the parent particle, independently of the
	details of its dark decay. Using the measured inclusive
	\(W\)- and \(Z\)-boson rates at \(13\,\mathrm{TeV}\), obtained
	from their leptonic channels and corresponding branching
	fractions, gives a combined production cross section of about
	\(0.25\,\mub\); the \(Z\) estimate uses the
	\(60\)--\(120\,\GeV\) dilepton window \cite{CMSWZ,PDG}.
	Even if both parents decayed exclusively into the relevant dark
	final state, this would be about \(15\%\) of the favorable
	ATLAS normalization before selection. On-shell Higgs decays
	are still more suppressed, as found in Sec.~\ref{sec:rate}.
	
	\begin{table*}[tb]
		\caption{\label{tab:alternatives} Central inclusive rates at \(13\,\mathrm{TeV}\) and ratios to the favorable fitted ATLAS rate. \(M\) is the pole mass for the first four rows; for scalar pairs it denotes the threshold \(2m_X\), with an upper invariant-mass limit of \(100\,\GeV\). The contact rate integrates \(20<Q/\GeV<100\). The last columns divide the largest rate in each theory envelope by \(1.7\,\mub\), assuming unit weighted response or, respectively, the nominal conditional SR shape with unit raw acceptance in Eq.~\eqref{eq:weighted-budget}. The latter does not assume the nominal \(15\%\) migration fraction after the track window or matching sideband yields. Loop portals assume unit dark branching fraction; the scalar-pair row gives the total Born production rate with both parents allowed to decay through the portal.}
		\begin{ruledtabular}
			\begin{tabular}{lccccc}
				& \multicolumn{3}{c}{Rate (\(\mub\)) at \(M\) (GeV)}
				& \multicolumn{2}{c}{Upper rate ratio (\%)} \\
				Production mechanism & 30 & 50 & 75 & Unit weight & Matched shape \\
				\hline
				CP-even scalar with heavy triplets & 0.0239 & 0.0113 & 0.00583 & 2.0 & 0.81 \\
				Pseudoscalar with heavy triplets & 0.0541 & 0.0257 & 0.0132 & 4.5 & 1.8 \\
				Universal quark vector, \(\Gamma_V/M_V=0.01\) &
				0.155 & 0.0405 & 0.0131 & 10.3 & 4.2 \\
				Flavor-optimized quark vector, \(\Gamma_V/M_V=0.01\) &
				0.330 & 0.0889 & 0.0298 & 21.8 & 8.9 \\
				Light scalar pairs, ordinary QCD & 2.53 & 0.379 & 0.0527 & 192 & 78 \\
				Heavy scalar exchange, five diagonal flavors &
				\multicolumn{3}{c}{\(2.94\times10^{-5}\)} & \(2.0\times10^{-3}\) &
				\(8.2\times10^{-4}\) \\
			\end{tabular}
		\end{ruledtabular}
	\end{table*}
	
	\subsection{Finite-width gluon and quark portals}
	\label{subsec:broad}
	
	The rate ceilings derived for narrow resonances rely on
	factorizing on-shell production from decay. If the mediator
	width is an appreciable fraction of its mass, events are also
	produced away from the pole, where the parton luminosities and
	the decay widths vary with invariant mass. We therefore describe finite-width production at Born level within an isolated-pole approximation, retaining the energy-dependent absorptive self-energy through the partial widths and neglecting its dispersive part and nonresonant amplitudes to the same final state. In ordinary dijet production, the interference between \(gg\to S\to gg\) and the QCD continuum depends on their relative amplitudes and phases; a distinct dark final state is orthogonal to that continuum. For a CP-even, pointlike gluon portal, the differential cross section in the dark invariant mass \(Q\) is
	\begin{equation}
		\frac{\dd\sigma_D}{\dd Q^2}
		=\frac{\pi}{8Q^2}{\cal G}_{gg}\!\left(\frac{Q^2}{s},\mu_F\right)
		\frac{\Gamma_g(Q)\Gamma_D(Q)}
		{(Q^2-M_S^2)^2+Q^2\Gamma^2(Q)} .
		\label{eq:broad-gg}
	\end{equation}
	The function \({\cal G}_{gg}\) is the gluon luminosity
	introduced in the gluon-fusion calculation, evaluated at the partonic scaling
	variable \(Q^2/s\). The quantities \(\Gamma_g(Q)\),
	\(\Gamma_D(Q)\), and \(\Gamma(Q)\) are respectively the
	off-shell gluonic, dark, and total widths in this prescription.
	We take \(\Gamma_g(Q)+\Gamma_D(Q)=\Gamma(Q)\) and impose equal
	partial widths at the pole,
	\(\Gamma_g(M_S)=\Gamma_D(M_S)=\delta M_S/2\), with
	\(\delta=\Gamma(M_S)/M_S\). For massless dark fermions,
	\(\Gamma_D(Q)\) grows linearly with \(Q\), whereas the
	pointlike gluon interaction gives a width proportional to
	\(Q^3[\alpha_s(\mu_R(Q))/\alpha_s(\mu_R(M_S))]^2\),
	where \(\mu_R(Q)\) is the renormalization scale used in the
	running strong coupling. For one Dirac fermion in the
	fundamental triplet of the dark gauge group, the Born choice
	\(\delta=0.30\) corresponds to \(y_D\simeq1.12\).
	For a vector coupled to \(u\bar u\), the same isolated-pole
	construction replaces the gluonic prefactor in
	Eq.~\eqref{eq:broad-gg} by \(4\pi{\cal Q}_u/(3Q^2)\), and
	both vector partial widths scale linearly with \(Q\) for
	massless fermions.
	
	We evaluate the off-shell production spectrum over \(20<Q/\GeV<100\), independently of the subsequent charged-track selection. For a vector of mass \(M_V=30\,\GeV\), the optimized
	quark current gives Born rates of \(2.72\,\mub\) at
	\(\delta=0.10\) and \(7.09\,\mub\) at \(\delta=0.30\).
	Even the upper theory variation at \(\delta=0.10\),
	\(3.31\,\mub\), is below the \(4.18\,\mub\) production
	requirement for the nominal signal-region weight and unit raw
	acceptance. By contrast, the central \(\delta=0.30\) rate
	would meet the fitted normalization if
	\(\epsilon_{\rm SR}^{\rm raw}\simeq0.83\). The vector rapidity, polarization and dark-hadron decays determine this fraction and the associated sideband response.
	
\begin{figure*}[tb]
		\centering
		\includegraphics[width=\textwidth]{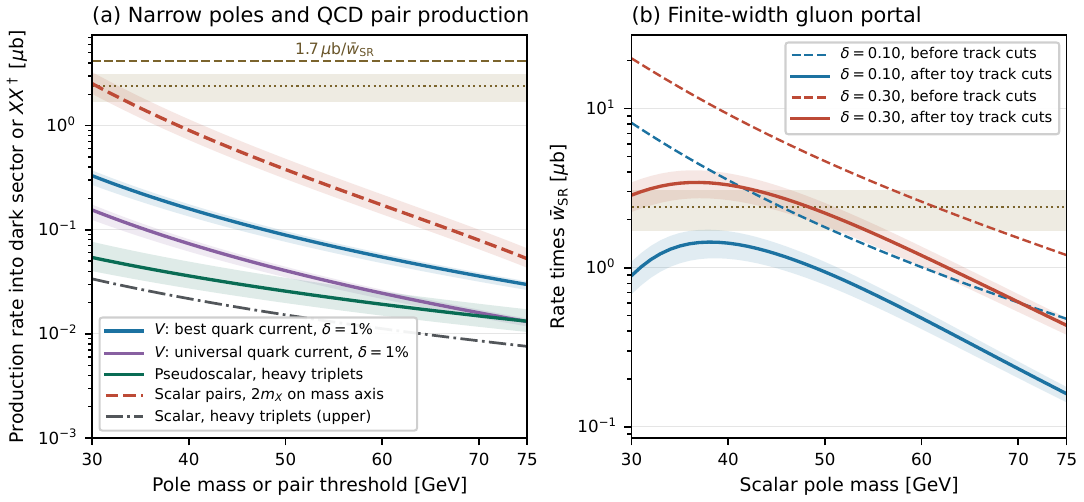}
		\caption{\label{fig:alternatives} Production-rate comparisons and
			an isolated-pole finite-width estimate, not experimental
			exclusion curves. The nominal signal-region ABCD nonclosure
			weight is \(\bar w_{\rm SR}\simeq0.407\): the ratio of the
			weighted to unweighted signal-region efficiencies for the
			ATLAS instanton template, \(0.061/0.15\). Its use assumes the nominal conditional
			SR shape, not the full nominal migration and sideband response.
			(a) Inclusive rates for narrow portals and Born production
			of light scalar pairs (plotted against the threshold
			\(2m_X\)). The brown band gives the fitted ATLAS visible rate,
			\(2.4\pm0.7\,\mub\). The brown dashed line is the
			\emph{inclusive} rate needed at its lower edge,
			\(1.7\,\mub/\bar w_{\rm SR}\), for unit raw signal-region
			acceptance; it is not a measured bound on an inclusive
			production cross section. (b) Born gluon-portal rates for
			\(\delta=\Gamma_S/M_S=0.10,0.30\), each multiplied by
			\(\bar w_{\rm SR}\), before (dashed) and after (solid) the
			idealized charged-track cuts. Solid curves additionally assign
			all toy-selected events to the signal region. The
			\(\delta=0.30\) prediction omits the real dispersive self-energy
			and amplitudes interfering in ordinary dijets.
			Central curves use CT18NLO; the NLO bands include PDF,
			\(\alpha_s\), and scale variations, while the Born bands vary
			scales and the CT18NLO and MSHT20 NLO PDF fits. The gray
			curve in (a) is the upper rate envelope for the heavy-triplet
			scalar.}
	\end{figure*}

	The gluon-fusion spectrum can provide a larger inclusive
	rate. To include the kinematic selection, we fold Eq.~\eqref{eq:broad-gg} with the
	track acceptance of Sec.~\ref{sec:kinematics} in invariant mass \(Q\) and
	longitudinal rapidity. The solid curves in Fig.~\ref{fig:alternatives} apply \(\bar w_{\rm SR}\) to the accepted rate at unit SR migration. This particle-level comparison assumes zero transverse recoil and perfect reconstruction, before including additional hadronic activity accompanying the primary scattering (the underlying event), triggering, tracking losses or sideband migration.
	
	For \(\delta=0.10\), the weighted track rate reaches \(1.45\,\mub\) centrally and
	\(1.73\,\mub\) at the upper edge of the scale and PDF envelope. At \(\delta=0.30\)
	and \(M_S=37\,\GeV\), the isolated-pole model gives \(28.47\,\mub\) inclusively
	and \(8.45\,\mub\) after the ideal track selection (\(29.7\%\)). Applying the
	nominal mean weight at unit migration gives \(3.44\,\mub\), with an envelope of
	\(2.73\)--\(4.09\,\mub\). The central excess would require about \(70\%\) of the
	track-selected events to enter the SR with this mean weight. By contrast, adopting
	the nominal instanton fraction of \(15\%\) gives \(0.52\,\mub\), about \(21\%\) of
	the central excess.
	
	Restricting the integral to \(Q<1.6M_S\) changes the central rate to
	\(3.23\,\mub\), a \(6.0\%\) reduction. The reduction measures the contribution of the high-mass tail within the running-width, pointlike prescription. The region near \(35\)--\(40\,\GeV\) is consequently of interest for a study of the microscopic vertex and experimental response.
	
	The large scalar rate is accompanied by a correspondingly
	strong effective gluon interaction. Requiring equal gluonic
	and dark widths at the pole for \(\delta=0.30\) gives
	\(\lvert g_{Sg}(M_S)\rvert=\sqrt{4\pi\delta}/M_S
	\simeq52.5\,\mathrm{TeV}^{-1}\) at \(M_S=37\,\GeV\).
	The dimensionless product \(\lvert g_{Sg}\rvert Q\), which
	indicates the momentum entering the dimension-five vertex,
	is \(1.94\) at the pole and reaches \(5.25\) at the upper
	integration boundary \(Q=100\,\GeV\) if the coefficient is
	held fixed. These dimensionless values motivate examining the energy dependence of the vertex over the integration range; a quantitative assessment of perturbative unitarity would instead involve scattering amplitudes. A microscopic form factor or a specified EFT validity range would provide the basis for a predictive finite-width rate.
	
	The squared resonant \(gg\to S\to gg\) amplitude gives \(31.7\,\mub\) over the
	same mass interval at Born level. Confronting this contribution with ordinary
	hadronic data requires the coherent continuum amplitude, dispersive self-energy
	and experimental selection. The large gluon vertex must have an origin beyond the
	heavy perturbative triplets, for example a nearby colored threshold. For
	comparison, coupling a scalar to the trace of the energy-momentum tensor via \(S
	T^\mu{}_{\mu}/f\) gives a leading five-flavor trace contribution of magnitude
	\(\alpha_s(23/3)/(2\pi f)\) \cite{PDGQCD,Radion}; this term alone would require
	\(f\) of order \(3\,\GeV\) at the \(37\,\GeV\) point.

	\paragraph{Recoil, underlying activity, and the signal region.}
	We fold the pointlike spectrum at \(M_S=37\,\GeV\) and
	\(\delta=0.30\) with the particle-level samples described in
	Appendix~\ref{app:atlasnew-pythia}. The longitudinal-boost calculation
	reproduces the rate of \(8.45\,\mub\) after the track cuts.
	Giving the dark pions the scalar recoil increases this rate to
	\(10.52\,\mub\). When the charged particles from the same collision
	are included, multiparton interactions (MPI) have the opposite
	effect. With MPI switched off, the rate including initial-state
	radiation and beam remnants is \(11.49\,\mub\). With the A14 tune it
	falls to \(2.82\pm0.04\,\mub\), where the error reflects finite
	Monte Carlo statistics. With the Monash tune it is
	\(2.60\pm0.04\,\mub\). At fixed \(Q=37\,\GeV\), the fraction above
	\(S_T=20\,\GeV\) is \(87.2\%\) with A14 and \(88.8\%\) with Monash.
	The upper edge of the track window is responsible for most of the
	loss.

	Let \(\sigma_{\rm fid}^{D}\) denote the particle-level rate in the
	track window, \(p_{\rm SR}^{D}\) the unweighted probability of
	entering the signal region conditional on this selection, and
	\(\bar w_D\) the mean nonclosure weight of those events.
	The direct weighted contribution to the signal region is
	\begin{equation}
	  \sigma_{\rm SR,dir}^{D}
	  = \sigma_{\rm fid}^{D}\,p_{\rm SR}^{D}\,\bar w_D .
	  \label{eq:atlasnew-direct}
	\end{equation}
	Using \(\bar w_D=0.061/0.15\) as a reference gives
	\(1.15\,\mub\) (A14) and \(1.06\,\mub\) (Monash) at unit
	migration. At the nominal instanton migration of \(15\%\), the
	direct rates are \(0.172\,\mub\) and \(0.158\,\mub\),
	respectively. For A14, reaching \(2.4\,\mub\) through the direct
	term at unit migration would require \(\bar w_D\geq0.852\).
	This condition allows for the fact that the average nonclosure
	weight can depend on the accepted signal shape.

	The exact ABCD subtraction also constrains the residual at fixed
	weights and background. Let \(N_{\rm fid}^{D}={\cal L}\sigma_{\rm fid}^{D}\),
	\(s_{\rm SR}^{A}\) be the unweighted signal count in the SR, and
	\(B_{\rm SR}^{\rm ABCD}=\sum_{ij\in{\rm SR}} B_iC_j/D\) the
	nominal background estimate, where \(D\) is the unweighted
	background count in the denominator sideband. In the notation of
	Eq.~\eqref{eq:abcd-response}, adding a nonnegative signal to either
	numerator sideband increases the background estimate. Hence
	\begin{align}
	  \Delta N_{\rm SR}
	  &\leq \bar w_D s_{\rm SR}^{A}
	     + B_{\rm SR}^{\rm ABCD}\frac{s^D}{D+s^D}
	     \nonumber\\
	  &\leq N_{\rm fid}^{D}\,
	     \max\!\left(\bar w_D,\frac{B_{\rm SR}^{\rm ABCD}}{D}\right).
	  \label{eq:atlasnew-abcd-bound}
	\end{align}
	The last step uses the disjointness of the SR and region \(D\).
	For the central pre-fit estimate
	\(B_{\rm SR}^{\rm ABCD}\simeq2.8\times10^4\) in
	Ref.~\cite{ATLASinstPublic}, the A14 rate requires
	\(D\lesssim3.3\times10^4\) to reach the central fitted yield under
	this bound and the reference mean weight. The public distributions
	and regional yields leave \(D\), the signal migrations, and
	\(\bar w_D\) undetermined for this calculation. A fit would also
	profile the background nuisance parameters.

	As a check using the published \(S_T\) distribution, consider any
	selection based only on its five bins. If \(a_k\in[0,1]\) is the
	probability of accepting bin \(k\), the maximal dark acceptance at
	\(\sum_k p_k^{\mathcal I}a_k=0.15\) is obtained by accepting bins in
	decreasing order of \(p_k^{D}/p_k^{\mathcal I}\). The A14 sample
	allows at most \(68.4\%\) in this test, or a direct weighted rate
	of \(0.78\,\mub\) with the reference mean weight. This test
	quantifies the information in \(S_T\) alone. The joint response of
	the experimental classifiers also depends on the four other inputs
	and their correlations.

	\paragraph{Finite fermion mass and the gluon vertex.}
	The scalar triangle form factor varies across the finite-width
	spectrum. We first vary its shape while keeping the original pole
	coupling and partial widths. At the A14 point, replacing the local
	vertex by the pole-normalized form factor for a triplet of mass
	\(20\,\GeV\) changes the rate after track cuts from \(2.82\) to
	\(2.64\,\mub\). This diagnostic uses the same two decay channels,
	with \(\Gamma_g(Q)\) evaluated from the varied vertex.
	In the explicit matching calculation we compute the gluonic
	coupling from the Yukawa interaction, include
	the open fermion channel, and add the dispersive fermion
	self-energies as specified in Appendix~\ref{app:atlasnew-offshell}.
	Even when we relax the original heavy-mass requirement to
	\(m_i\geq M_S/2\), the one-loop matching of at most ten color
	triplets with \(\lvert y_i\rvert\leq\sqrt{4\pi}\) gives
	\begin{equation}
	  |g_{Sg}(M_S)|
	  \leq \frac{\alpha_s^{(5)}(M_S)}{\pi M_S}
	           10\sqrt{4\pi}
	  = 41.7\,\mathrm{TeV}^{-1}.
	  \label{eq:atlasnew-mass-ceiling}
	\end{equation}
	The numerical value is for \(M_S=37\,\GeV\). The closed-threshold triangle is at most \(3/2\) in the
	normalization of the matching formula. Thus the equal-width point,
	which requires \(52.5\,\mathrm{TeV}^{-1}\), cannot be reached
	within this closed-channel class.

	For ten triplets with a common Yukawa coupling of unity, pole
	matching gives \(g_{Sg}(M_S)=9.72\) and
	\(6.78\,\mathrm{TeV}^{-1}\) at fermion masses of 20 and
	\(25\,\GeV\), respectively. The inclusive rates are 1.92 and
	\(1.01\,\mub\), of which 0.187 and \(0.094\,\mub\)
	survive the A14 track selection. At \(m_F=25\,\GeV\) omitting
	the dispersive terms while keeping the same partial widths would
	give \(0.096\,\mub\). The deficit in this example comes
	predominantly from the normalization of the matched vertex. These
	light-triplet points probe the threshold dependence at fixed
	ordinary proton PDFs and \(\alpha_s^{(5)}\). Establishing their
	phenomenological viability requires the effect of new colored states
	on QCD input fits and direct and precision constraints.
	
	\subsection{Colored exchange and light colored pairs}
	\label{subsec:color-exchange}
	
	The remaining possibility is to connect the ordinary and
	dark sectors through a particle carrying both gauge charges.
	If this state is heavy compared with the momentum transfer,
	its exchange generates a suppressed contact interaction;
	if it is light enough to be pair produced, the suppression
	associated with an off-shell propagator can be avoided.
	Consider a scalar \(X\) that couples an ordinary down quark
	\(d\) to a dark Dirac fermion \(\chi\) through
	\(\lambda X^\dagger\overline\chi P_R d+\mathrm{h.c.}\),
	where \(\lambda\) is a Yukawa coupling and
	\(P_R=(1+\gamma_5)/2\) is the right-chiral projector
	\cite{Emerging,CMSemerging}. The field
	\(X\) transforms as \((\mathbf 3,\mathbf 1)_{-1/3}\)
	under ordinary color, weak isospin, and hypercharge, and as
	an antifundamental under the dark gauge group.
	For dark color multiplicity \(N_D=3\), the Born-level
	partonic rate for \(d\bar d\to\chi\bar\chi\), mediated by
	\(t\)-channel exchange of a scalar of mass \(m_X\), obeys
	the contact-limit upper bound
	\begin{equation}
		\widehat\sigma(d\bar d\to\chi\bar\chi)
		\leq \frac{N_D}{3}\frac{|\lambda|^4 Q^2}
		{192\pi m_X^4}.
		\label{eq:contact}
	\end{equation}
	Here \(Q\) is the invariant mass of the produced dark-fermion
	pair and \(\widehat\sigma\) denotes the partonic cross section.
	The inequality follows from the spacelike propagator,
	\(\lvert m_X^2-t\rvert\geq m_X^2\), in the kinematic region
	considered. For \(m_X\geq1\,\mathrm{TeV}\) and
	\(\lvert\lambda\rvert\leq\sqrt{4\pi}\), integration over
	\(20<Q/\GeV<100\) gives less than \(0.011\,\mathrm{nb}\)
	for a single down-quark current. Allowing five independent
	flavor-diagonal currents at the same coupling cap increases
	the rate to less than \(0.035\,\mathrm{nb}\). Thus heavy
	exchange remains strongly suppressed in this low-invariant-
	mass region for the specified flavor structure.
	
	When \(X\) is sufficiently light, ordinary QCD can instead
	produce an on-shell \(X X^\dagger\) pair, without the
	\(m_X^{-4}\) contact suppression. For the dark triplet
	considered here, Fig.~\ref{fig:alternatives} includes the
	Born production of three degenerate ordinary-color triplet
	scalars. At \(m_X=15\,\GeV\), integrating up to the pair
	invariant-mass cutoff \(Q_{X X^\dagger}=100\,\GeV\)
	gives a central cross section of \(2.53\,\mub\), with a
	\(2.02\)--\(3.26\,\mub\) range under scale and PDF
	variations. It decreases to \(0.38\,\mub\) at
	\(m_X=25\,\GeV\). The use of ordinary QCD parton
	distributions in this Born comparison neglects the change
	that new light colored states would induce in the running of
	\(\alpha_s\) and in the fitted parton distributions. If both
	parents decay through the portal, the final state also
	contains two ordinary quarks, so its joint track
	distribution need not resemble that of a single isotropic
	dark decay \cite{Emerging,CMSemerging}.
	
	The electroweak charges of the light colored scalars connect their QCD pair-production rate to precision measurements of the \(Z\) width.
	For the assignment above, the singlet scalar has no
	weak-doublet mixing and the \(Z\) boson can decay into
	\(X X^\dagger\) pairs whenever \(2m_X<M_Z\). Its additional
	tree-level partial width is
	\begin{equation}
		\Delta\Gamma_Z =
		\frac{3N_D M_Z}{48\pi}
		\left(\frac{e\,s_W}{3c_W}\right)^2
		\left(1-\frac{4m_X^2}{M_Z^2}\right)^{3/2}.
		\label{eq:zx}
	\end{equation}
	Here \(M_Z\) is the \(Z\)-boson mass, \(e\) the electromagnetic coupling, and
	\(s_W=\sin\theta_W\), \(c_W=\cos\theta_W\) the weak mixing functions. The factor
	\(3N_D\) counts ordinary and dark color states. With \(M_Z=91.1876\,\GeV\),
	\(s_W^2=0.23122\), and \(\alpha_{\rm em}=e^2/(4\pi)=1/128\) as Born inputs, the
	additional widths are approximately \(15.0\), \(10.4\), and \(4.7\,\mathrm{MeV}\)
	at \(m_X=15,25,35\,\GeV\), respectively, compared with the \(2.3\,\mathrm{MeV}\)
	experimental uncertainty on the total width \cite{PDGZ}. The corresponding central
	pair rates decrease from \(2.53\) to \(0.379\) and \(0.079\,\mub\). Thus the
	largest production rate occurs where the extra electroweak width is most
	pronounced. A quantitative electroweak fit would combine the additional width with the Standard Model prediction and its correlated uncertainties for each charge assignment and decay scenario.
	
	\section{Track kinematics and discrimination}
	\label{sec:kinematics}
	
	\subsection{Invisible transverse momentum}
	
	A substantial invisible energy fraction need not imply large missing transverse
	momentum: at zero parent recoil the primary transverse momenta cancel, so
	independent assignments of stable hadrons generate only a statistical imbalance.
	
	To quantify this effect, consider \(N\) primary dark hadrons with
	transverse momenta \(\mathbf p_{T,i}\), whose sum is the parent transverse
	momentum \(\mathbf p_{T,S}=\sum_i\mathbf p_{T,i}\). Let
	\(\xi_i\) equal one if hadron \(i\) is invisible and zero otherwise,
	with independent probability \(\mathbb P(\xi_i=1)=r\). The total invisible
	transverse momentum is then
	\(\mathbf p_{T,\mathrm{inv}}=\sum_i\xi_i\mathbf p_{T,i}\).
	This quantity refers to stable dark-hadron momenta; a detector-level
	missing-momentum measurement also depends on the reconstruction of all
	visible final-state particles. At fixed primary momenta, the expectation \(\mathbb E_\xi\) over the
	invisible assignments gives
	
	\begin{align}
		\mathbb E_\xi[\mathbf p_{T,\mathrm{inv}}]
		&=r\,\mathbf p_{T,S}, \nonumber\\
		\mathbb E_\xi[p_{T,\mathrm{inv}}^2]
		&=r^2p_{T,S}^2+r(1-r)\sum_i p_{T,i}^2 .
		\label{eq:missing-exact}
	\end{align}
	The recoil term vanishes for \(\mathbf p_{T,S}=0\), leaving the fluctuation from
	the random invisible subset. For a parent at rest with \(N\) dark hadrons of mass
	\(m_{\rm dh}\) and equal energy \(M_S/N\), an isotropic average gives
	
	\begin{equation}
		\langle p_{T,\mathrm{inv}}^2\rangle
		= \frac{2r(1-r)}{3}
		\left(\frac{M_S^2}{N}-Nm_{\rm dh}^2\right).
		\label{eq:missing-mass}
	\end{equation}
	Here the angular brackets include the averages over directions and
	invisible assignments, whereas the preceding expectation
	\(\mathbb E_\xi\) held the hadron momenta fixed. In the
	ultrarelativistic limit, \(M_S/N\gg m_{\rm dh}\), the root-mean-square
	(rms) invisible transverse momentum therefore scales as \(N^{-1/2}\)
	for fixed parent mass and invisible probability. At \(M_S=50\,\GeV\),
	\(N=20\), and \(r=0.30\), the massless expression gives
	\(4.2\,\GeV\), although the mean invisible energy in the parent rest
	frame is \(rM_S=15\,\GeV\).
	
	Correlated stability assignments instead contribute
	\(\sum_{ij}\operatorname{Cov}(\xi_i,\xi_j)\,\mathbf p_{T,i}\cdot\mathbf p_{T,j}\)
	to the second moment. An invisible back-to-back pair, for example, carries no net
	transverse momentum. The \(N^{-1/2}\) scaling therefore depends on the
	independence and energy-sharing assumptions.
	
	\subsection{Idealized charged-track selection}
	
	The invisible component influences the momentum balance, whereas the
	ATLAS analysis uses charged tracks to reconstruct the soft hadronic
	final state. We therefore first ask how often a simple dark-hadron
	decay model satisfies the charged-track selection, separating this
	kinematic question from detector reconstruction and classifier response.
	We consider a scalar produced at longitudinal rapidity \(y_S=0\),
	where \(y_S=\frac12\ln[(E_S+p_{z,S})/(E_S-p_{z,S})]\) in terms of its
	energy \(E_S\) and beam-axis momentum \(p_{z,S}\), and with vanishing
	transverse momentum. It decays into \(N=20\) dark hadrons
	of mass \(m_{\rm dh}=1\,\GeV\), arranged in equal-energy, oppositely
	directed pairs with isotropic pair axes. Each hadron is stable with
	probability \(r\); an unstable hadron decays isotropically in its own
	rest frame into \(\pi^+\pi^-\) with probability \(0.60\), or into
	\(\pi^0\pi^0\) otherwise.
	
	Prompt decays are assumed because displaced pions may fail the impact-parameter
	cuts. At \(M_S=37\,\GeV\) the primary boost is \(\beta\gamma\simeq1.56\), with
	\(\beta=v/c\) and \(\gamma=(1-\beta^2)^{-1/2}\). A sufficient condition for
	negligible displacements is \(\beta\gamma c\tau_{\rm dh}\ll1\,\mathrm{mm}\), where
	\(\tau_{\rm dh}\) is the proper lifetime. We compute the kinematic acceptance,
	without a lifetime-dependent tracking efficiency, requiring at least two charged
	pions with \(p_T>0.5\,\GeV\), \(|\eta|<2.5\), and \(10<S_T<20\,\GeV\).
	Appendix~\ref{app:kin} specifies the sampling and boosts.
	
	\begin{table}[tb]
		\caption{\label{tab:toy} Results for \(2\times10^5\) idealized showers
			per point at zero parent rapidity and transverse recoil.
			\(F_{\mathrm{kin}}\) is the percentage of generated events with at
			least two charged tracks satisfying \(p_T>0.5\,\GeV\) and
			\(|\eta|<2.5\), and with \(10<S_T<20\,\GeV\).
			The mean charged-track multiplicity and invisible transverse-momentum
			rms refer to events passing these cuts. Binomial statistical errors
			on \(F_{\mathrm{kin}}\) are below \(0.12\) percentage points.}
		\begin{ruledtabular}
			\begin{tabular}{ccccc}
				\(M_S\) (GeV) & \(r\) & \(F_{\mathrm{kin}}\) (\%) &
				\(\langle N_{\mathrm{trk}}\rangle\) &
				\(p_{T,\mathrm{inv}}^{\mathrm{rms}}\) (GeV) \\
				\hline
				30 & 0.30 & 12.8 & 13.65 & 1.73 \\
				40 & 0.30 & 64.4 & 12.78 & 2.85 \\
				50 & 0.00 & 36.8 & 14.13 & 0.00 \\
				50 & 0.30 & 74.6 & 12.14 & 3.86 \\
				50 & 0.60 & 33.4 & 10.13 & 4.29 \\
				60 & 0.30 & 56.4 & 11.22 & 4.82 \\
				75 & 0.30 & 28.3 & 9.87 & 6.23 \\
			\end{tabular}
		\end{ruledtabular}
	\end{table}
	
	The finite \(S_T\) window makes the accepted fraction nonmonotonic in
	both the parent mass and the invisible content. At \(r=0.30\), the
	largest acceptance among the sampled masses occurs at
	\(M_S=50\,\GeV\): most \(30\,\GeV\) events have too little charged
	transverse momentum, whereas at larger masses an increasing fraction
	exceeds the upper edge of the window. The same competition appears at
	fixed mass when stable dark hadrons remove energy from the charged
	final state. For \(M_S=50\,\GeV\), after the individual-track cuts but
	before the \(S_T\) restriction, the mean \(S_T\) decreases from
	\(21.5\) to \(15.1\) and then to \(8.6\,\GeV\) as \(r\) increases
	from zero to 0.30 and 0.60. Increasing the invisible fraction can
	therefore first raise and then lower the accepted event fraction.
	At \(r=0.30\), the rms invisible transverse momentum is
	\(3.84\,\GeV\) before event selection, in agreement with
	Eq.~\eqref{eq:missing-mass}, and \(3.86\,\GeV\) after the cuts.
	
	The fraction \(F_{\mathrm{kin}}\) in Table~\ref{tab:toy} thus isolates the kinematic part of the response \(A_D\epsilon_D\).
	
	\subsection{Angular correlations and toy-shower stability}
	\label{subsec:toy-angles}
	
	The angular correlations may change even at similar track-window acceptance
	because they depend on primary energy sharing and momentum balance. For
	\(n=N_{\mathrm{trk}}\geq2\) accepted tracks with pseudorapidities \(\eta_i\), we
	use
	
	\begin{align}
		\overline\eta&=\frac{1}{n}\sum_{i=1}^{n}\eta_i,\nonumber\\
		\overline{|\Delta\eta|}&=\frac{2}{n(n-1)}
		\sum_{i<j}|\eta_i-\eta_j|, \label{eq:toy-angles}\\
		\sigma_{\Delta\phi}&=\left[
		\frac{2}{n(n-1)}\sum_{i<j}
		(|\Delta\phi_{ij}|-\overline{|\Delta\phi|})^2
		\right]^{1/2},\nonumber
	\end{align}
	Here \(|\Delta\phi_{ij}|\in[0,\pi]\) is the smaller azimuthal separation in
	radians, and \(\overline{|\Delta\phi|}\) its mean over the \(n(n-1)/2\) unordered
	pairs. Thus \(\sigma_{\Delta\phi}\) is a population standard deviation in radians.
	Bars denote within-event averages and angle brackets denote averages over selected
	events. We use these particle-level observables to compare the two prescriptions, since a direct comparison with ATLAS would require matching its angular convention.
	
	The equal-energy antipodal construction used above enforces momentum
	conservation, but it also correlates the primary directions in a
	specific way. To determine whether the selected track distributions
	are driven by this pairing, we compare it with a second prescription.
	In the latter, \(N\) directions are independently sampled isotropically;
	their momentum vectors are then centered to have zero vector sum and
	rescaled until the sum of their on-shell energies equals the parent
	invariant mass \(Q\). Both constructions conserve energy and momentum exactly, with the second providing a rotationally invariant kinematic sample with fluctuating primary-hadron energies and no imposed antipodal partners. Appendix~\ref{app:kin} specifies its phase-space sampling.
	
\begin{figure*}[tb]
		\centering
		\includegraphics[width=0.90\textwidth]{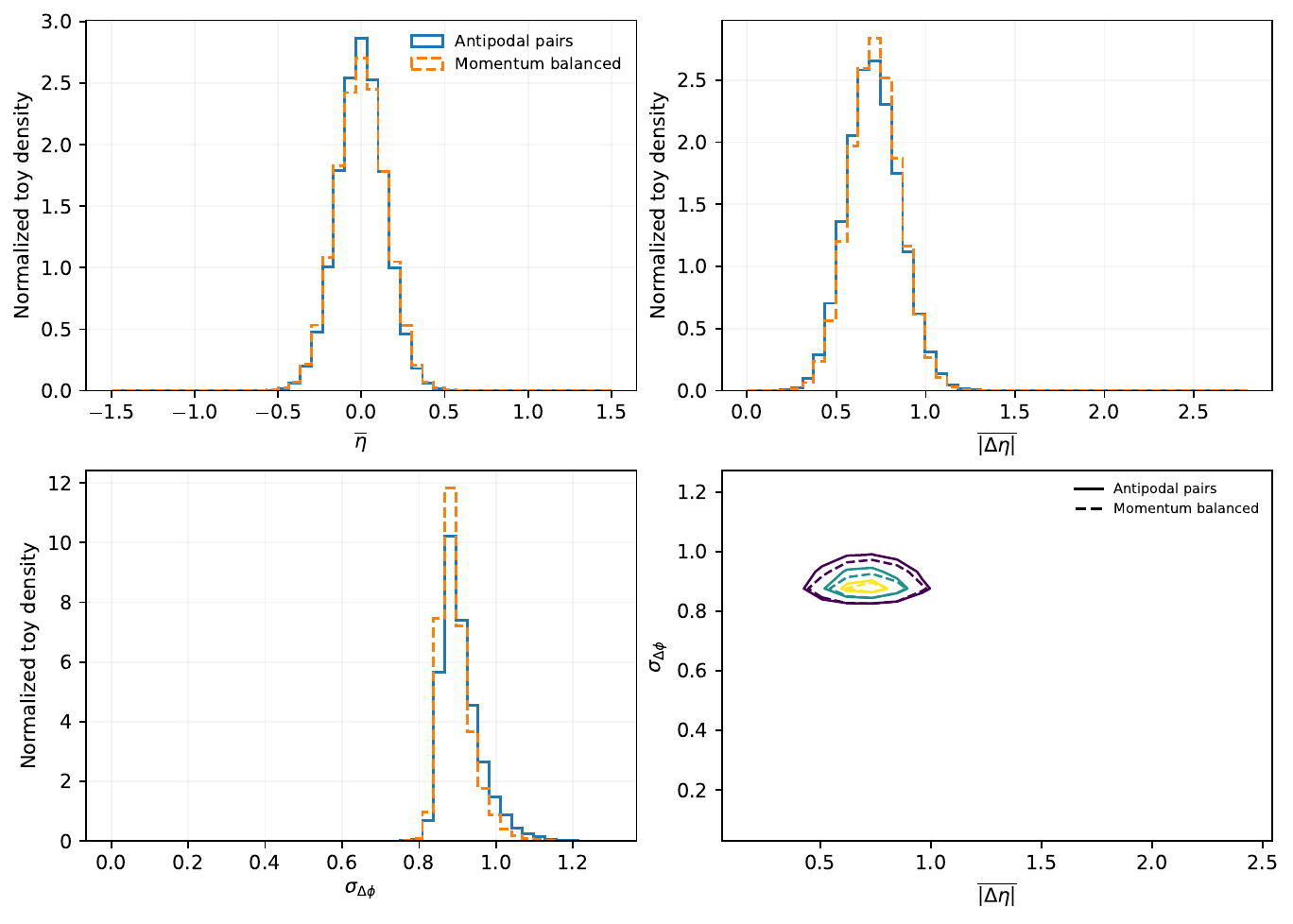}
		\caption{\label{fig:toy-angles} Kinematic-model dependence of
			particle-level angular observables after the requirements
			\(p_T>0.5\,\GeV\), \(|\eta|<2.5\), at least two accepted
			tracks, and \(10<S_T<20\,\GeV\). For \(Q=37\,\GeV\),
			\(N=20\), \(m_{\rm dh}=1\,\GeV\), \(r=0.30\), and
			\(10^5\) generated events per prescription, solid curves denote
			fixed-energy antipodal pairs and dashed curves denote an isotropic,
			exactly momentum-balanced construction with fluctuating energies.
			The first three panels show normalized distributions of the
			quantities defined in Eq.~\eqref{eq:toy-angles}; the final
			panel overlays contours of their joint density in the
			\((\overline{|\Delta\eta|},\sigma_{\Delta\phi})\)
			plane at \(20\), \(50\), and \(80\%\) of each model's
			maximum binned density. \(\sigma_{\Delta\phi}\) is in radians. Both samples have
			zero parent recoil and rapidity; neither simulates dark hadronization, the
			detector, or the ATLAS classifiers.}
	\end{figure*}

	For \(N=20\), \(m_{\rm dh}=1\,\GeV\), \(r=0.30\), and the same
	charged branching probability, both samples are evaluated at zero
	parent rapidity and transverse recoil. With \(10^5\) generated events
	per prescription at \(Q=37\,\GeV\), the respective track-window
	acceptances are \(52.02\pm0.16\%\) and \(51.88\pm0.16\%\), where
	the quoted uncertainties are binomial Monte Carlo errors. The two
	acceptances remain close across the additional sampled masses
	\(Q=30,40,50,60,75\,\GeV\): with \(3\times10^4\) events per model
	and mass, their absolute differences do not exceed \(1.3\) percentage
	points. The angular distributions, however, retain sensitivity to
	the kinematic prescription. In particular,
	\(\langle\sigma_{\Delta\phi}\rangle\) changes from \(0.909\) to
	\(0.896\), and the maximum separation between the empirical cumulative
	distributions of this observable is \(0.11\). Figure~\ref{fig:toy-angles}
	shows the corresponding one-dimensional distributions and joint
	angular structure. The angular correlations thus retain sensitivity to the primary kinematics beyond that of the integrated track acceptance.
	
	The particle-level acceptance also depends on the composition of the shower. The stable fraction, primary multiplicity,
	and hadron mass also determine how much charged transverse momentum
	survives the event selection. We vary these inputs individually at
	fixed \(Q=37\,\GeV\), generating \(10^5\) events per point, and
	report the resulting acceptances in Table~\ref{tab:toy-robustness}.
	The reference configuration gives \(52.2\%\). Reducing the stable
	fraction from \(r=0.30\) to \(0.20\) increases this value to
	\(69.8\%\), whereas \(r=0.40\) lowers it to \(32.8\%\). Changes
	in \(N\) produce similarly substantial variations, while those from
	the smaller range of tested dark-hadron masses are more modest. The
	absolute binomial uncertainty of each acceptance is at most
	\(0.2\) percentage points.
	
	These fixed-rapidity variations characterize the sensitivity of the kinematic acceptance to the shower inputs. Propagating them to the \(3.44\,\mub\) rate requires the corresponding acceptance over \((Q,y)\), while a fitted signal further depends on the angular and sideband response.
	
	\begin{table}[tb]
		\caption{\label{tab:toy-robustness} Track-window acceptance under
			one-at-a-time changes of the primary multiplicity \(N\), dark-hadron
			mass \(m_{\rm dh}\), and stable fraction \(r\), at
			\(Q=37\,\GeV\) and \(y_S=p_{T,S}=0\). Each point uses
			\(10^5\) toy events, with a charged decay probability of \(0.60\).
			Only track kinematics is tested; the classifier is not applied.}
		\begin{ruledtabular}
			\begin{tabular}{cccc}
				\(N\) & \(m_{\rm dh}\) (GeV) & \(r\) & \(F_{\rm kin}\) (\%)\\
				\hline
				20 & 1.0 & 0.30 & 52.2\\
				16 & 1.0 & 0.30 & 58.6\\
				24 & 1.0 & 0.30 & 38.6\\
				20 & 1.0 & 0.20 & 69.8\\
				20 & 1.0 & 0.40 & 32.8\\
				20 & 0.7 & 0.30 & 52.5\\
				20 & 1.3 & 0.30 & 51.7\\
			\end{tabular}
		\end{ruledtabular}
	\end{table}
	
	\subsection{Comparison with the public ATLAS track distributions}
	\label{subsec:atlasnew-comparison}

	We compare the pointlike scalar sample at
	\(M_S=37\,\GeV\) and \(\delta=0.30\) with the public histograms
	in Figs.~1(a)--1(d) of Ref.~\cite{ATLASinstPublic}. We reconstruct
	the published bin contents from the vector figures and use the same
	bins for the simulation. Both use \(p_T>0.5\,\GeV\),
	\(|\eta|<2.5\), and \(10<S_T/\GeV<20\). The simulated cut on
	the track origin is applied to generator-level particles. The ATLAS
	curves use reconstructed tracks, and the simulated curves are
	at particle level. We compare shapes before the classifier selection and
	normalize each curve to unity in the displayed bins.

	\begin{figure*}[tb]
	  \centering
	  \includegraphics[width=0.90\textwidth]{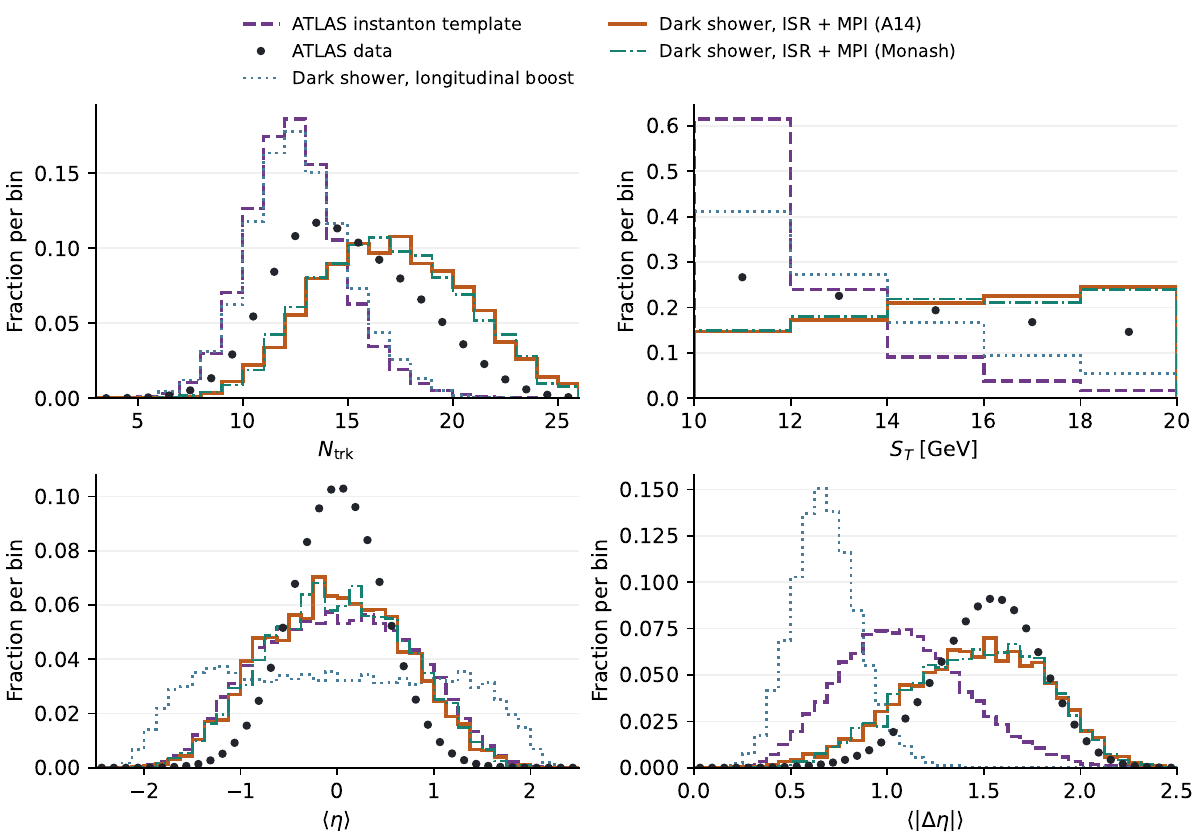}
	  \caption{Charged-track observables in the fiducial window.
	  The measured shapes and the nominal instanton template are
	  digitized from ATLAS Figs.~1(a)--1(d)~\cite{ATLASinstPublic}.
	  The dark-shower curves use the pointlike
	  \(M_S=37\,\GeV\), \(\Gamma_S/M_S=0.30\) spectrum over
	  \(20<Q/\GeV<100\). The curve with longitudinal boosts uses
	  the dark pions only. The A14 and Monash curves include recoil
	  and the charged particles from initial-state radiation,
	  beam remnants and multiparton interactions. Each panel is
	  normalized over its displayed bins. The data are inclusive
	  in the track window and dominated by minimum-bias events.}
	  \label{fig:atlasnew-fiducial}
	\end{figure*}

	The track multiplicity of the longitudinal-only sample is close
	to that of the nominal instanton template in the displayed bins.
	Once the same-collision activity is included, the binned mean
	increases from 12.73 to 17.07 with A14 and 16.95 with Monash,
	compared with 12.58 for the ATLAS instanton template. The binned
	mean \(S_T\) is \(15.50\,\GeV\) with A14 and
	\(15.42\,\GeV\) with Monash, compared with \(12.20\,\GeV\)
	for the instanton template. If \(p_k\) and \(q_k\) are two
	normalized histograms, the distance \(\tfrac12\sum_k|p_k-q_k|\)
	between the A14 sample and the instanton template is 0.57, 0.53,
	0.06, and 0.41 for \(N_{\rm trk}\), \(S_T\), \(\langle\eta\rangle\),
	and \(\langle|\Delta\eta|\rangle\), respectively. These differences
	show why transferring the nominal instanton migration to this
	dark-shower sample requires a classifier-level comparison.

	We tested the azimuthal normalization against the published
	PYTHIA 8 reference in ATLAS Fig.~1(e), whose binned mean is
	0.192. A PYTHIA 8.317 A14 minimum-bias sample, reweighted to match
	the public one-dimensional \(N_{\rm trk}\) and \(S_T\)
	marginals, gives 0.295 for the folded separation divided by
	\(\pi\), and 0.148 when divided by \(2\pi\).
	Using a signed wrapped separation divided by \(2\pi\) gives
	0.286, while taking an absolute unwrapped separation divided by
	\(2\pi\) gives 0.230. The public definition specifies the
	standard deviation of the pair separations. It leaves the folding
	and normalization needed to reproduce this panel unspecified.
	Figure~\ref{fig:atlasnew-fiducial} therefore uses the other four
	inputs.

	\subsection{Joint track distributions and charm}
	
	The event topology provides a more selective test than a track-window
	count alone. ATLAS associates the excess with relatively low charged
	multiplicity, a broad distribution of the event-mean pseudorapidity,
	small mean separations in pseudorapidity, and enhanced isotropy
	\cite{ATLASinst}. A dark shower would have to reproduce these features
	jointly at fixed \(S_T\). In the soft unclustered energy pattern (SUEP)
	scenario, the primary dark-hadron multiplicity can be large
	\cite{Albouy,CMSsuepScouting}, although invisible states and tracking
	thresholds can reduce the measured number of charged tracks and alter
	their angular correlations.
	
	A complementary distinction concerns flavor. The nominal instanton
	sample contains a primary \(c\bar c\) pair, while a dark-sector portal
	need not produce charm. The fraction of selected events containing a
	reconstructed open-charm hadron can therefore be studied in the same
	\((S_T,N_{\mathrm{trk}})\) bins as the soft-track topology. We define
	
	\begin{equation}
		R_c(S_T,N_{\mathrm{trk}})
		=\frac{N_{\mathrm{charm}}}{N_{\mathrm{sel}}},
		\label{eq:charm}
	\end{equation}
	Here \(N_{\mathrm{sel}}\) is the number of selected events in a given
	\((S_T,N_{\mathrm{trk}})\) bin, and \(N_{\mathrm{charm}}\) counts those
	containing at least one reconstructed open-charm hadron. In the
	instanton sample this observable is related to the primary
	\(c\bar c\) pair \cite{ATLASinst}. By contrast, if the portal
	conserves ordinary charm, a dark hadron with zero charm and mass
	below \(2m_{D^0}\), where \(m_{D^0}\) is the neutral \(D\)-meson mass,
	cannot decay into an open-charm hadron--antihadron pair. Charm from
	ordinary radiation, the underlying event, or the minimum-bias
	background remains possible, so the comparison depends on
	fragmentation and on charm-reconstruction acceptance and efficiency.
	
	The tagged-charm fraction and reconstructed missing transverse momentum probe
	flavor and the invisible component, respectively. If sufficient charm pairs are
	available, the conditional distribution of \((\Delta\phi_{D\bar D},\Delta y_{D\bar
		D})\) at fixed \((S_T,N_{\mathrm{trk}})\) offers additional information. Here
	\(D,\bar D\) are reconstructed open-charm hadrons and antihadrons, with azimuthal
	and rapidity differences \(\Delta\phi_{D\bar D}\) and \(\Delta y_{D\bar D}\). Their discrimination power can be assessed by comparing the competing mechanisms at consistent charm normalization and reconstruction acceptance.
	
	\section{Soft QCD and tests of the excess}
	\label{sec:soft-qcd}
	
	The fitted instanton normalization is approximately \(2.3\) times the central
	prediction after selection. This is compatible with the published production
	uncertainty, since scale variations change the nominal inclusive rate by factors
	of roughly \(24\) upward and \(20\) downward \cite{Khoze,Amoroso,ATLASinst}. Event
	shapes and flavor composition provide independent tests.
	
	Ordinary soft QCD is another possible source of the excess. ATLAS observes 32\,789
	signal-region events against a post-fit background of about 28\,800
	\cite{ATLASinst}. Holding that background fixed, a shape-compatible addition of
	about \(14\%\) would account for the difference. ATLAS finds pre-fit nonclosure up
	to \(20\%\) for EPOS, a distinct quantity, and an alternative EPOS reweighting
	gives \(3.0\sigma\). The fitted signal strength is compatible with zero in the
	higher windows \(20<S_T<30\,\GeV\) and \(30<S_T<40\,\GeV\). A background
	interpretation must therefore reproduce the joint classifier and sphericity
	distributions without spoiling these tests.
	
	Several hadronic mechanisms can modify the ABCD transfer. Diffractive
	scattering involves color-singlet exchange, which can leave a proton intact or
	excite it into a hadronic system. Fluctuations in the mass of this system and
	the fragmentation of the proton remnants affect the charged multiplicity and
	rapidity gaps, i.e., intervals with little or no particle production. In
	nondiffractive collisions, several pairs of partons can scatter within the same
	proton--proton interaction. These multiparton interactions (MPI) correlate
	\(S_T\) and \(N_{\rm trk}\) with the underlying event. The color connections
	between the outgoing partons determine the strings that subsequently fragment
	into hadrons. Color reconnection changes these connections, for example by
	reassigning gluons to other strings or forming junctions of three color lines,
	and can thus alter angular separations at fixed multiplicity \cite{CMSCRTunes}.
	
	The EPOS LHC event generator combines string fragmentation, beam remnants, and
	a core--corona description in which dense regions evolve collectively while
	the dilute component fragments through strings \cite{EPOSLHC}. Adjusting the
	model parameters to reproduce inclusive minimum-bias data (generator tuning)
	need not fix the conditional correlations in the nearly isotropic tail at
	\(10<S_T<20\,\GeV\). Control and validation data can then test which variations of the generator account for the observed nonclosure.
	
	The effect of these mechanisms on the ABCD estimate can be understood
	from the correlations induced both within different types of hadronic
	events and by their relative abundances. Let \(U\) and \(V\) be
	indicator variables, equal to one when an event passes a fixed
	threshold on the first or second classifier score, respectively,
	and zero otherwise. Suppose the sample contains two physical event
	classes, labeled \(i=1,2\), with fractions \(f\) and \(1-f\).
	For each class, define \(p_{Ui}=\mathbb{E}[U\mid i]\) and
	\(p_{Vi}=\mathbb{E}[V\mid i]\), the probabilities of passing
	the respective thresholds, and
	\(C_i=\operatorname{Cov}(U,V\mid i)\), their within-class
	covariance. The law of total covariance then gives
	\begin{align}
		\operatorname{Cov}(U,V)
		={}& fC_1+(1-f)C_2 \nonumber\\
		&+f(1-f)(p_{U1}-p_{U2})(p_{V1}-p_{V2}).
		\label{eq:mixture}
	\end{align}
	The first two terms describe within-class correlations, while the last can survive
	even if \(C_1=C_2=0\) when both class means differ. Changes in
	MPI, hadronization, or the relative class abundances can therefore affect closure
	without appreciably changing some marginal distributions.
	
	A quantitative test of this interpretation would vary the diffractive
	mass spectrum, MPI activity, and color-reconnection model within
	validated generator configurations, and propagate the resulting
	joint classifier distributions through the same sideband procedure
	used by ATLAS. Event sphericity and prompt open charm measured in
	fixed track bins would provide complementary tests of an instanton
	component, while forward energy flow and rapidity gaps would help
	isolate changes in the diffractive contribution \cite{ATLASinst}.
	
	A dark process associated with soft inelastic scattering would have a different
	normalization. At \(13\,\mathrm{TeV}\), \(\sigma_{\rm inel}=78.1\,\mathrm{mb}\),
	so \(\sigma_{\rm exc}=2.4\,\mub\) corresponds to \(3.1\times10^{-5}\) of inelastic
	collisions \cite{ATLASinelastic}. Let \(f_{\rm soft}\) be the fraction
	participating in a given soft process and \(P_D\) the conditional probability of
	dark production. With a compatible fitted response, Eq.~\eqref{eq:weighted-budget}
	implies
	\begin{equation}
		f_{\rm soft}P_D =
		\frac{\sigma_{\rm exc}}
		{\sigma_{\rm inel}\bar w_{\rm SR}\epsilon_{\rm SR}^{\rm raw}} .
		\label{eq:soft-branch}
	\end{equation}
	For \(\epsilon_{\rm SR}^{\rm raw}=0.10\) and the nominal \(\bar w_{\rm SR}\) of
	Eq.~\eqref{eq:weighted-budget}, the central rate requires \(f_{\rm
		soft}P_D\simeq7.6\times10^{-4}\). A mechanism restricted to a smaller fraction of
	collisions, for example diffraction, needs a larger conversion probability. Its
	dynamics must determine that probability and the ABCD response.
	
	\section{Conclusions}
	\label{sec:conclusions}
	
	We have investigated the production of low-mass dark showers as a possible
	contribution to the excess reported by ATLAS in its search for QCD instantons.
	Our analysis establishes quantitative bounds on several perturbative mechanisms
	connecting the Standard Model to a confining dark sector. In particular, the
	interplay between heavy-fermion matching and QCD asymptotic freedom constrains
	the strength of the effective gluonic interaction. Within the mass and Yukawa
	ranges considered, heavy vectorlike color triplets can account for at most
	\(2.0\%\) of the favorable fitted rate for a scalar mediator and approximately
	\(4.5\%\) for a pseudoscalar in the unit-weighted-response comparison. Direct
	production through quark currents yields larger cross sections, although the
	narrow vector configurations considered here remain insufficient to reproduce
	the excess.
	
	For the broad scalar reference point at \(M_S=37\,\GeV\) and
	\(\Gamma_S/M_S=0.30\), the particle-level rate in the ATLAS track
	window falls from \(8.45\,\mub\) with longitudinal boosts alone
	to \(2.60\)--\(2.82\,\mub\) when we include recoil and
	same-collision activity in PYTHIA. An explicit light-fermion
	triangle with Yukawa couplings of order unity gives still smaller
	rates, even before applying a classifier. The track multiplicity
	and \(S_T\) distributions of the simulated broad point differ
	from those of the nominal instanton template. Extracting a
	dark-shower contribution from the data would require its joint
	classifier and sideband response. Light colored particles offer
	another production channel, subject to the electroweak precision
	constraints associated with their contribution to the \(Z\) width.

	The observed excess remains compatible with the theoretical uncertainty of QCD
	instanton production. Correlations generated by ordinary soft-QCD processes also
	warrant investigation. Measurements of charged-track correlations, open charm,
	and forward activity could help discriminate between these mechanisms and
	dark-sector production. More generally, our results identify the limitations of
	specific perturbative portals and motivate the exploration of alternative
	mechanisms in a kinematic region where nonperturbative QCD and dark-sector
	dynamics may give rise to similar experimental signatures.
	
	\section*{Acknowledgments}
	A. C. and G. P. acknowledge partial financial support from MIUR.
	The authors acknowledge support from the Istituto Nazionale di Fisica
	Nucleare (INFN) through the Iniziativa Specifica QGSKY.
	
	\section*{Data Availability}
	
	The numerical data and computational codes supporting
	the findings of this study are available from the
	corresponding author upon reasonable request.
	The input parton distributions are available through
	LHAPDF \cite{LHAPDF6}, while the ATLAS reference
	distributions and auxiliary data are available in
	Ref.~\cite{ATLASinstPublic}.

	\appendix
	
	\section{Reproduction of the kinematic calculation}
	\label{app:kin}
	
	For an even multiplicity \(N\), we enforce momentum conservation by drawing
	\(N/2\) independent isotropic directions (uniform \(\cos\theta\in[-1,1]\) and
	\(\phi\in[0,2\pi)\)) and including their opposites. Each hadron has energy
	\(E=M_S/N\) and momentum \(p\hat{\mathbf n}_i\), with \(p=\sqrt{E^2-m_{\rm
			dh}^2}\). We draw stability labels independently as in
	Eq.~\eqref{eq:missing-exact}.
	
	To determine which dark-hadron decays produce accepted charged
	tracks, we generate the two-pion decay in the parent hadron's rest
	frame and transform its daughters to the scalar rest frame. For a
	charged decay, we use \(m_{\pi^\pm}=0.13957039\,\GeV\) and draw an
	isotropic direction \(\hat{\mathbf u}\) for one pion. Each daughter
	has energy \(E_\pi^\ast=m_{\rm dh}/2\), with opposite momenta
	\begin{equation}
		\mathbf k_\pm^\ast
		=\pm\sqrt{(E_\pi^\ast)^2-m_{\pi^\pm}^2}\,\hat{\mathbf u}.
	\end{equation}
	The boost follows the primary dark-hadron direction
	\(\hat{\mathbf n}_i\), with Lorentz factor
	\(\gamma=E/m_{\rm dh}\) and velocity \(\beta=p/E\). The
	three-momentum of each pion in the scalar rest frame is therefore
	\begin{align}
		\mathbf k_\pm
		&= \mathbf k_\pm^\ast
		+\bigl[(\gamma-1)(\mathbf k_\pm^\ast\cdot\hat{\mathbf n}_i)
		+\gamma\beta E_\pi^\ast\bigr]\hat{\mathbf n}_i .
	\end{align}
	Only the charged decay products contribute to the track sample. For
	each pion we obtain its pseudorapidity from
	\(\eta=\operatorname{arsinh}(k_z/k_T)\), where \(k_z\) and \(k_T\)
	are its longitudinal and transverse momentum components, before
	applying the selection cuts. The selected events then determine the
	mean charged-track multiplicity and the mean squared transverse vector
	sum of the stable primary hadrons.
	
	The antipodal construction fixes the energy of each primary hadron
	as well as the pairwise momentum balance. To assess the dependence of
	the angular observables on this choice, we repeat the calculation with
	an isotropic, momentum-balanced prescription that permits unequal
	primary energies, using the same two-body decay kinematics. We draw
	\(N\) independent isotropic unit vectors \(\mathbf u_i\), subtract
	their mean to form
	\(\mathbf v_i=\mathbf u_i-N^{-1}\sum_j\mathbf u_j\), and assign
	\(\mathbf p_i=a\mathbf v_i\). The positive factor \(a\) is found
	for each event by imposing
	\(\sum_i\sqrt{m_{\rm dh}^2+a^2|\mathbf v_i|^2}=Q\), where
	\(Q\) is the invariant mass available to the dark hadrons. This
	ensures \(\sum_i\mathbf p_i=0\) and total energy \(Q\), while
	allowing the individual energies to fluctuate. The prescription is
	rotationally invariant, although it does not generate uniform
	Lorentz-invariant many-body phase space. After assigning the same
	stability and decay channels as in the antipodal construction, we
	compute the pairwise azimuthal differences, wrapped into
	\(\Delta\phi\in[-\pi,\pi]\).
	
	For Fig.~\ref{fig:toy-angles}, each prescription is sampled with
	\(10^5\) events using the PCG64 pseudorandom generator and integer
	seeds \(20261123\) and \(20261124\). In the balanced sample, the
	maximum residuals of total energy and momentum per event are
	\(1.5\times10^{-11}\,\GeV\) and \(8\times10^{-15}\,\GeV\),
	respectively. The mass-dependent comparison uses
	\(3\times10^4\) events per model and mass, with recorded integer
	seeds and results supplied in a separate table. As a cross-check,
	the original paired-shower variation program gives
	\(F_{\rm kin}=74.8\%\) and
	\(\langle N_{\rm trk}\rangle=12.14\) at
	\(Q=50\,\GeV\), \(r=0.30\), in agreement with
	Table~\ref{tab:toy} within sampling fluctuations.
	
	The reference acceptances in Table~\ref{tab:toy} are computed
	with \(200\,000\) PCG64 events per point in batches of \(5000\).
	The integer seed is \(20261122+100M_S/\GeV+10r\), where \(r\)
	is the stable-hadron probability. Within each batch the primary
	directions are drawn first, followed by the stability labels, the
	charged-decay labels, and the decay directions; each angular draw
	uses the polar cosine before the azimuth. The \(N/2\) opposite
	directions are appended after the original ones in the event record.
	We test momentum conservation for the primary hadrons and their pion
	daughters. In the order of the nonzero-\(r\) entries in
	Table~\ref{tab:toy}, the unselected root-mean-square (rms)
	invisible transverse momenta are \(1.87\), \(2.90\), \(3.84\),
	\(4.10\), \(4.73\), and \(6.04\,\GeV\). Their agreement with
	Eq.~\eqref{eq:missing-mass} provides a direct check of the
	statistical momentum-partition calculation.
	
	\subsection{Recoil and charged activity at particle level}
	\label{app:atlasnew-pythia}

	We use PYTHIA 8.317~\cite{Pythia83Showers} to generate a stable
	color-singlet scalar in gluon fusion. At each of 15 fixed
	nominal masses between 20 and \(100\,\GeV\) we generate 5000
	events with MPI for each of the A14 and Monash
	tunes~\cite{A14Showers,MonashShowers} and 2500 A14 events with
	MPI off. The initial-state shower starts at the factorization
	scale. We use the scalar four-momentum after showering and replace
	it by the antipodal dark-hadron decay of Sec.~\ref{sec:kinematics},
	with \(N=20\), \(m_{\rm dh}=1\,\GeV\), \(r=0.30\), and a charged-pion
	branching probability of 0.60 for unstable dark hadrons. The decay
	conserves the scalar four-momentum. To vary the amount of activity
	included in the selection we use either the recoil-boosted dark
	pions alone or those pions together with the final charged
	particles from the same PYTHIA event. The leading-order comparison
	uses the longitudinal boost from the hard incoming momentum
	fractions and omits all other particles.

	The PYTHIA decays are enabled for particles with proper decay
	length below \(10\,\mathrm{mm}\). Charged particles from the
	generator must satisfy the track cuts in Sec.~\ref{sec:atlas},
	with the two impact parameters evaluated along straight
	trajectories from the production point. Dark-pion origins are
	prompt. We require at least two accepted charged particles and
	form \(S_T\) from all accepted tracks. The simulation models one
	collision and uses ideal track reconstruction. The azimuthal
	diagnostic uses 100000 inelastic A14 events and matches the two
	public marginal distributions. ATLAS uses a joint reweighting in
	\(N_{\rm trk}\) and \(S_T\).

	At each scalar mass we reweight the Born gluon momentum fractions
	to CT18NLO using the product of the two PDF ratios. We interpolate
	the fiducial fraction and each unnormalized histogram probability
	linearly in the dark invariant mass and integrate them with the
	spectrum in Eq.~\eqref{eq:broad-gg}. The quoted statistical
	errors use the weighted Monte Carlo variance at each mass node.
	The systematic effect of changing the tune is reported separately
	through the two fiducial rates. The underlying-event study
	uses the same antipodal dark-hadron model as the rate convolution
	and retains its dependence on the multiplicity, dark-hadron mass,
	and stable fraction.

	\section{Production convolution and uncertainty bands}
	\label{app:rate}
	
	To include virtual and real radiation we evaluate the inclusive NLO gluon-fusion
	expressions in Eqs.~(3.61)--(3.67) of Ref.~\cite{DjouadiHiggs} with five light
	flavors and heavy-fermion coefficients, replacing the Born normalization by
	\(\sigma_0=\pi\lvert g_{Sg}^{(0)}(\mu_R)\rvert^2/64\). The finite virtual
	coefficient is \(11/2\). The leading coefficient runs according to
	\begin{equation}
		g_{Sg}^{(0)}(\mu_R)
		=g_{Sg}^{(0)}(M_S)\frac{\alpha_s(\mu_R)}{\alpha_s(M_S)} .
		\label{eq:ggf-running}
	\end{equation}
	The reference cap on the coefficient is imposed at \(M_S\), rather
	than independently at each \(\mu_R\), so that scale variations
	refer to the same input interaction.
	
	The hadronic calculation also requires parton distribution functions
	(PDFs), evaluated here with LHAPDF 6.5.5 at factorization scale
	\(\mu_F\). Let \(x_1,x_2\) be the momentum fractions carried by
	the two incoming partons, and let \(f_i(x,\mu_F)\) denote the PDF
	of species \(i\). At fixed product \(u=x_1x_2\), we integrate
	\(x_1f_i(x_1,\mu_F)x_2f_j(x_2,\mu_F)\) over the parton-pair
	rapidity \(y\), using \(x_{1,2}=\sqrt u\,\exp(\pm y)\).
	Both proton orderings and all five light flavors are included in the
	\(gq\) and \(q\bar q\) channels. For the real-emission contribution
	we integrate in \(\ln z\), where \(z=\tau/u\) and
	\(\tau=M_S^2/s\), with \(s\) the squared proton--proton
	center-of-mass energy.
	
	The real-emission kernels contain plus distributions, whose endpoint
	subtractions must be retained in the numerical convolution. For
	\([h(z)]_+\) acting on a test function \(f(z)\), we implement
	\begin{align}
		\int_\tau^1\dd z\,[h(z)]_+ f(z)
		&=\int_\tau^1\dd z\,h(z)\,[f(z)-f(1)] \nonumber\\
		&\quad -f(1)\int_0^\tau\dd z\,h(z).
		\label{eq:plus-rate}
	\end{align}
	The scan uses a \(1\,\GeV\) mass spacing, 64 Gauss--Legendre nodes on the positive
	rapidity half-interval (symmetric proton--proton integrand), and 128 nodes in
	\(\ln z\). Doubling both quadrature orders changes the central CT18NLO results by
	relative amounts below \(10^{-4}\) at \(M_S=30,50,75\,\GeV\).
	
	We estimate the theory spread by varying \(\mu_R,\mu_F\) independently by factors
	\(1/2,1,2\) about \(M_S\), retaining the seven pairs with
	\(1/2\leq\mu_R/\mu_F\leq2\). At each pair we use asymmetric Hessian errors from
	CT18NLO (29 eigenvector pairs at 90\% CL, divided by \(1.645\) to obtain
	one-standard-deviation errors) and MSHT20 NLO (\texttt{MSHT20nlo\_as118}, 32 pairs
	at one standard deviation). Both central fits use \(\alpha_s(M_Z)=0.118\).
	Dedicated CT18 refits at 0.116 and 0.120 determine the upward and downward shifts
	relative to central CT18; these shifts are added linearly to the corresponding
	Hessian errors of both fits. The smallest lower and largest upper rates over the
	two fits and seven scale pairs define the envelope \([\sigma_-,\sigma_+]\).
	
	We translate this production envelope into the fraction of the
	fitted ATLAS excess that the scalar rate could supply. The darker
	band in Fig.~\ref{fig:shower-rate} is obtained by dividing
	\([\sigma_-,\sigma_+]\) by the central excess rate
	\(2.4\,\mub\). The lighter band also propagates its quoted
	experimental uncertainty, using \(\sigma_-/(3.1\,\mub)\) for the
	lower edge and \(\sigma_+/(1.7\,\mub)\) for the upper edge.
	Because the production calculation retains the narrow-width and
	heavy-fermion approximations, these bands represent the specified
	variation of theoretical and fitted rate normalizations, rather
	than experimental confidence intervals for a dark-sector model.
	
	The coupling requirements in Fig.~\ref{fig:uv-coupling} follow
	from the same rate envelope because, at fixed mass, the gluon-fusion
	cross section scales quadratically with the effective coupling.
	Applying Eq.~\eqref{eq:required-coupling} with unit dark branching
	fraction and efficiency gives the lower and upper coupling bounds
	by multiplying \(g_{\rm ref}\) by the square roots of
	\((1.7\,\mub)/\sigma_+\) and
	\((3.1\,\mub)/\sigma_-\), respectively.
	
	The heavy-fermion approximation also assumes that the partonic
	energies relevant to real radiation do not probe the new-fermion
	thresholds strongly. Restricting the real-emission convolution to
	partonic energies below \(1\,\mathrm{TeV}\) changes the inclusive
	rate by less than \(0.6\%\) over the mass scan for the central
	members of both PDF sets and all seven scale pairs.
	
	The gluonic interaction that produces the scalar also generates
	decays into ordinary QCD partons. A fixed upper bound on the total
	width therefore constrains the dark branching fraction, which must
	be included when determining the largest possible visible dark rate.
	We use the inclusive NLO hadronic width with
	\(n_f=5\) light flavors \cite{SpiraGGF,DjouadiHiggs}. At the
	reference coupling \(g_{\rm ref}\), the width-to-mass ratio
	\(\gamma_{\rm ref}\) is
	\begin{align}
		\gamma_{\rm ref}
		&=\frac{M_S^2 g_{\rm ref}^2}{8\pi}
		\left[\frac{\alpha_s(\mu_R)}{\alpha_s(M_S)}\right]^2
		\left[1+\frac{\alpha_s(\mu_R)}{\pi}K_{\rm had}\right], \nonumber\\
		K_{\rm had}
		&=\frac{95}{4}-\frac{7n_f}{6}
		+\frac{33-2n_f}{6}\ln\frac{\mu_R^2}{M_S^2}.
		\label{eq:nlo-had-width}
	\end{align}
	where \(K_{\rm had}\) contains the NLO virtual and real QCD
	corrections, including the \(ggg\) and \(gq\bar q\) final states.
	
	The maximal dark contribution at fixed coupling is obtained by
	assigning the available width, after ordinary hadronic decays, to
	the dark channel. With the notation of
	Eq.~\eqref{eq:nlo-width-envelope}, let
	\(\sigma_{\rm ref}\) be the reference production cross section,
	\(\sigma_{\rm exc}\) the target visible rate, and
	\(\delta_{\max}\) the upper bound on \(\Gamma_S/M_S\).
	The quadratic bound in the dimensionless squared-coupling ratio
	\(x\) can reach \(\sigma_{\rm exc}\) only when its discriminant
	is nonnegative:
	\begin{equation}
		D=1-\frac{4\gamma_{\rm ref}\sigma_{\rm exc}}
		{\sigma_{\rm ref}\delta_{\max}}\geq0 .
	\end{equation}
	Here \(D\) denotes this algebraic discriminant. When
	\(D\geq0\), the smaller solution gives the minimum squared
	coupling compatible with the target rate,
	\begin{equation}
		x_{\rm min}
		= \frac{2\sigma_{\rm exc}}
		{\sigma_{\rm ref}(1+\sqrt D)} .
		\label{eq:width-root}
	\end{equation}
	At each of the seven scale pairs, we combine the upper production
	rate allowed by the PDF and \(\alpha_s\) variations with the
	smallest \(\gamma_{\rm ref}\) among the four coupling choices.
	These extrema give an upper envelope for the achievable dark rate;
	the width-constrained curve takes the smallest allowed
	\(g_{\rm ref}\sqrt{x_{\rm min}}\) across scale pairs at
	\(\sigma_{\rm exc}=1.7\,\mub\).
	
	\subsection{Independent evaluation with the inclusive coefficient functions}
	\label{app:atlasnew-kernel}

	For \(\tau=M_S^2/s\), define
	\(\mathcal L_{ij}(u)=u\,\dd L_{ij}/\dd u\), including both
	beam orderings for the mixed and quark--antiquark channels.
	The cross-check uses
	\begin{equation}
	  \frac{\sigma_{\rm NLO}}{\sigma_0} =
	  {\cal G}_{gg}(\tau) +
	  \frac{\alpha_s(\mu_R)}{\pi}
	  \sum_{ij}\int_{\tau}^{1}\dd z\,
	        \mathcal L_{ij}(\tau/z)\,G_{ij}^{(1)}(z),
	  \label{eq:atlasnew-independent-nlo}
	\end{equation}
	with \(\sigma_0=\pi|g_{Sg}^{(0)}(\mu_R)|^2/64\).
	The functions \(G_{ij}^{(1)}\) are those of
	Eqs.~(8)--(13) of Ref.~\cite{CataniGGFCrossCheck} for five
	light flavors. We evaluate the \(\delta(1-z)\) contribution
	and the endpoint subtractions of the plus distributions analytically.
	The luminosities are evaluated from splines in \(\ln x\) and
	\(\ln\mu_F^2\) of the central PDF grids and interpolated in
	\(\ln u\) for adaptive integration. At \(M_S=50\,\GeV\) the
	CT18NLO rate changes by less than \(10^{-4}\,\mathrm{nb}\) when
	the luminosity grid spacing is halved and the number of rapidity
	nodes is doubled.

	\section{Convolutions for the alternative portals}
	\label{app:alternatives}
	
	For the alternative portals, the common starting point is the
	relation between resonance production and its decay into the
	incoming partons. In the narrow-width limit, reversing the two-body
	decay gives Eq.~\eqref{eq:q-width}. For a color-singlet resonance
	of mass \(M\) and spin \(J\), let \(\hat s\) denote the
	squared partonic center-of-mass energy and \(n_i\) the number of
	spin and color states of incoming parton \(i\). The factor
	multiplying \(\Gamma_i\delta(\hat s-M^2)\), where
	\(\Gamma_i\) is the relevant partial width in the stated channel,
	is \(16\pi^2(2J+1)(1+\delta_{ij})/(n_i n_j M)\).
	Here \(\delta_{ij}\) distinguishes identical incoming species.
	For gluons, \(n_g=16\) and the decay width includes the
	identical-particle factor, whereas for quark--antiquark production
	\(n_q=6\) and both proton orderings are included through
	Eq.~\eqref{eq:q-lumi}. Multiplication by the dark branching
	fraction \(\Gamma_D/\Gamma\), followed by convolution with the
	PDFs, yields Eqs.~\eqref{eq:nwa} and \eqref{eq:q-width}.
	When the narrow-width approximation is relaxed, the squared
	propagator and the partial widths are retained at the running
	invariant mass \(Q\), as in Eq.~\eqref{eq:broad-gg}. Their
	normalization is consistent with the narrow-width limit because
	\(1/[(Q^2-M^2)^2+Q^2\Gamma^2(Q)]\) integrates to
	\(\pi/(M\Gamma)\) in that limit.
	
	For quark-initiated vector production, real radiation and virtual
	QCD corrections are included through the massless inclusive
	Drell--Yan coefficient functions in Eqs.~(3.19)--(3.21) of
	Ref.~\cite{DjouadiHiggs}. Writing
	\(z=M^2/\hat s\), the convolution uses the flavor luminosity
	\({\cal Q}_q(\tau/z,\mu_F)\) and the corresponding
	\((q+\bar q)g\) luminosity, with the perturbative expansion in
	the \(\alpha_s/\pi\) convention. The coupling factor in the
	production numerator is proportional to the Born partial width
	into a quark flavor. When this width is instead fixed at its
	physical inclusive value, we divide the luminosity by
	\(1+\alpha_s(M)/\pi\), the massless-flavor QCD correction
	\cite{PDGQCD}, consistently through NLO. We optimize the dark
	and quark partial widths after applying these corrections.
	
	For the pseudoscalar portal, the heavy-fermion real-emission
	kernels are the same as for the scalar, whereas the finite virtual
	coefficient is \(6\) rather than \(11/2\)
	\cite{SpiraGGF,DjouadiMSSMHiggs}. Both calculations use the PDFs,
	seven-scale variations, Hessian uncertainties, and \(\alpha_s\)
	refits specified in Appendix~\ref{app:rate}.
	
	Colored scalar exchange provides a second distinction between
	virtual production at low momentum transfer and on-shell production
	of a light colored pair. For \(XX^\dagger\) production we use the
	Born \(gg\) and \(q\bar q\) QCD cross sections of a complex
	color-triplet scalar \cite{KramerPair,PDGLeptoquark}, multiplied
	by the dark-color multiplicity; this includes only production
	through ordinary QCD. For the contact process, the squared
	massless matrix element averaged over incoming spins and colors is
	\((N_D/3)|\lambda|^4 t^2/[4(m_X^2-t)^2]\), where \(N_D\)
	is the number of dark colors, \(\lambda\) is the portal
	coupling, \(m_X\) is the exchanged scalar mass, and \(t\) is
	the momentum transfer. Integrating over \(t\) yields the upper
	bound in Eq.~\eqref{eq:contact}.
	
	The hadronic continuum rates are integrated in \(\ln Q^2\), with
	central renormalization and factorization scales
	\(\mu_R=\mu_F=Q\) for both the continuum and finite-width
	calculations. Their envelopes are obtained from the same seven
	scale pairs and the two central PDF fits. Since the pair-production
	calculation is at Born level with ordinary-QCD parton distributions,
	its quoted variation does not incorporate additional radiative
	corrections from a strongly coupled portal or the change in the
	proton PDFs induced by light colored particles.
	
	The finite-width production rate must be folded with the
	charged-track acceptance because the invariant-mass and rapidity
	distributions determine which dark-hadron decays fall in the ATLAS
	track window. For the convolution shown in
	Fig.~\ref{fig:alternatives}, we use the shower prescription of
	Sec.~\ref{sec:kinematics} with stable fraction \(r=0.30\).
	At each invariant mass on a \(1\,\GeV\) grid between 20 and
	\(100\,\GeV\), we generate \(40\,000\) decays. We then boost
	the charged-pion longitudinal momenta over a rapidity grid of
	spacing 0.25, apply the same particle-level cuts, and interpolate
	the passing fraction bilinearly in \(Q\) and \(|y|\).
	This acceptance enters the \(gg\) luminosity in
	Eq.~\eqref{eq:broad-gg} before integration over rapidity.
	
	The numerical integration uses 64 quadrature nodes on the positive
	rapidity half-interval and 128 nodes for the partonic convolution.
	To resolve the resonance structure, the invariant-mass integration
	maps \(Q^2\) to
	\(\arctan[(Q^2-M^2)/(M\Gamma(M))]\).
	Doubling the quadrature orders changes the pointwise narrow-vector
	and pseudoscalar rates by less than \(2\times10^{-4}\) at the
	checked masses \(30,\,50,\,75\,\GeV\), while the inclusive Born rates
	change by less than \(10^{-5}\). Halving the mass and rapidity
	grid spacings and increasing the decay sample to \(60\,000\)
	changes the track-folded rates by less than \(0.3\%\) at those
	masses and the four evaluated widths. These comparisons test the
	numerical integration and interpolation within the specified
	particle-level model.
	
	\subsection{Finite fermion mass in the scalar spectrum}
	\label{app:atlasnew-offshell}

	For \(N_F\) degenerate Dirac color triplets of mass \(m_F\) and
	Yukawa coupling \(y_F\), we use
	\begin{equation}
	  g_{Sg}(Q)=\frac{\alpha_s^{(5)}(Q)}{3\pi}
	     \frac{N_F y_F}{m_F}\,
	     {\cal F}\!\left(\frac{Q^2}{4m_F^2}\right),
	  \label{eq:atlasnew-offshell-g}
	\end{equation}
	where \({\cal F}(t)=3[t+(t-1)f(t)]/(2t^2)\) and
	\(f(t)=\arcsin^2\sqrt{t}\) below threshold. Above threshold,
	\(f(t)=-[\ln((1+\beta)/(1-\beta))-i\pi]^2/4\) with
	\(\beta=\sqrt{1-1/t}\)~\cite{DjouadiHiggs}. For the diagnostic
	at fixed pole coupling, we multiply the local running vertex by
	\({\cal F}(Q^2/4m_F^2)/{\cal F}(M_S^2/4m_F^2)\).
	In the matching calculation we define
	\(\beta_F(Q)=\sqrt{\max(0,1-4m_F^2/Q^2)}\). The partial widths are
	\begin{align}
	 \Gamma_g(Q)&=\frac{|g_{Sg}(Q)|^2 Q^3}{8\pi},\\
	 \Gamma_F(Q)&=\frac{3N_Fy_F^2}{8\pi}\,Q\,\beta_F^3(Q),\\
	 \Gamma_D(Q)&=Q\!\left[\delta-
	          \frac{\Gamma_g(M_S)+\Gamma_F(M_S)}{M_S}\right].
	\end{align}
	The last expression treats the dark fermion as massless and
	holds the total width at the reference mass fixed.

	For a fermion of mass \(m\), let \(s'=Q^2\) and define the finite
	two-point integral
	\begin{equation}
	 B_0(s';m,m)=-\int_0^1\dd x\,
	       \ln\!\left[\frac{m^2-s'x(1-x)-i0}{M_S^2}\right].
	\end{equation}
	The scalar self-energy contains the term
	\(3Ny^2(s'-4m^2)B_0(s';m,m)/(8\pi^2)\).
	We subtract the real part and its first derivative at
	\(s'=M_S^2\), so any polynomial of first degree in \(s'\)
	drops out. The imaginary part satisfies
	\(\operatorname{Im}\Pi(s')=Q\Gamma_{F}(Q)\) for an ordinary
	fermion loop, with the analogous relation for the massless dark
	fermion. The positive absorptive width in Eq.~\eqref{eq:broad-gg}
	is then \(\Gamma_g+\Gamma_F+\Gamma_D\), and the real inverse
	propagator is \(Q^2-M_S^2+\operatorname{Re}\Pi_R(Q^2)\),
	including both fermion loops. We omit the higher-order
	dispersive gluon term. The mass spectrum retains the Born
	gluon luminosity and uses the same mass range as the pointlike
	calculation.

	\section{Topological interpretation and axion couplings}
	\label{sec:axions}
	
	Finite-energy instanton scattering and the QCD axion potential both involve gluon
	topology, but the latter probes the response of the vacuum to its effective angle.
	The topological charge density and effective angle are
	\begin{equation}
		q(x)=\frac{\alpha_s}{8\pi}G^A_{\mu\nu}\widetilde G^{A\mu\nu},
		\qquad \vartheta=\bar\theta+\frac{a}{f_a},
		\label{eq:qtop}
	\end{equation}
	where \(G^A_{\mu\nu}\) is the QCD field-strength tensor,
	\(\widetilde G^{A\mu\nu}=\epsilon^{\mu\nu\rho\sigma}
	G^A_{\rho\sigma}/2\) is its dual,
	\(\bar\theta\) is the physical QCD vacuum angle,
	\(a\) is the axion field, and \(f_a\) is its decay constant.
	The zero-momentum topological susceptibility measures the curvature
	of the vacuum energy density \(E_{\rm vac}(\vartheta)\) with
	respect to the angle \(\vartheta\); it therefore determines the
	QCD axion mass through
	\begin{equation}
		m_a^2f_a^2=\chi_{\rm QCD}(0)
		=\left.\frac{\partial^2 E_{\rm vac}(\vartheta)}
		{\partial\vartheta^2}\right|_{\vartheta=0},
		\label{eq:suscept}
	\end{equation}
	which is not determined by the normalization of a finite-energy instanton cross section \cite{Grilli,Gorghetto}.
	For example, if a quark is exactly massless, an anomalous chiral
	rotation removes the vacuum angle and gives
	\(\chi_{\rm QCD}(0)=0\), while instanton-induced scattering can
	still occur when external quark states saturate the fermion zero
	modes \cite{tHooft,Khoze}.
	
	An axionlike particle (ALP) can also couple directly to the
	topological charge density, but a bound on such a coupling requires
	an observable that depends on the ALP field. In the operator
	normalization used here, the gluonic interaction is
	\begin{equation}
		{\cal L}_{aG}\supset C_g(\mu)\,a\,G^A_{\mu\nu}
		\widetilde G^{A\mu\nu}=\frac{a}{f_G}\,q,
		\qquad \frac{1}{f_G}=\frac{8\pi C_g(\mu)}{\alpha_s(\mu)},
		\label{eq:CG}
	\end{equation}
	where \(C_g(\mu)\) is the coefficient at renormalization scale \(\mu\) and \(f_G\)
	the interaction scale. The ATLAS hadronic template cannot determine \(C_g\) or
	\(f_a\) without an axion-dependent observable. For comparison, CMS dijet angular
	data constrain \(|C_g|<0.42\,\mathrm{TeV}^{-1}\) at \(95\%\) CL for
	\(m_a=1\,\mathrm{MeV}\) in a specified single-operator scenario, provided the
	effective theory covers the analyzed range \cite{CMSdijet}. Cosmological
	implications require an explicit axion or dark-sector history.

\end{document}